\documentclass[11pt,a4paper]{article}
\usepackage{jheppub}
\usepackage[T1]{fontenc}
\usepackage{amssymb}
\usepackage{mathtools}
\usepackage{amsmath}
\usepackage{bm}
\usepackage{stackengine}
\usepackage{scalerel}
\usepackage{framed}
\usepackage{mathtools}

\usepackage{color}
\usepackage{bbold}
\usepackage{bm}
\usepackage{latexsym}
\usepackage{braket}
\usepackage{slashed}
\numberwithin{equation}{section}

\makeatletter
\newcommand{\doublewidetilde}[1]{{%
  \mathpalette\double@widetilde{#1}%
}}
\newcommand{\double@widetilde}[2]{%
  \sbox\z@{$\m@th#1\widetilde{#2}$}%
  \ht\z@=.9\ht\z@
  \widetilde{\box\z@}%
}
\makeatother

\title{ Celestial conformal blocks of  massless scalars II: nontrivial monodromy and spin}

\author{YaoHui Liu}
\author[1]{and Wei Fan~\note{Corresponding author. (The administrative policy of our university requires us to put students' name in the first place, so we did not follow the convention of arranging the names in the alphabet order. We apologize for this. ) }}
\affiliation{Department of Physics, School of Science, Jiangsu University of Science and Technology,
	Zhenjiang, 212100, China}

\emailAdd{liuyaohui233@gmail.com}
\emailAdd{fanwei@just.edu.cn}

\abstract{
We study the conformal block decomposition of celestial amplitudes of massless scalars, focusing on the nontrivial-monodromy sector left unanalyzed in arXiv:2311.11345. This sector involves the Appell-type functions $F_1$ and $G_2$ with mixed arguments, for which the blocks cannot be obtained from a direct Burchnall-Chaundy expansion. We derive new expansion formulas for these functions, which yield blocks carrying complex spins $J=-1-2n+i\lambda$, with $\lambda\in\mathbb R$ and scaling dimension $\Delta=1$. These blocks satisfy crossing symmetry and provide the spinning counterparts of the spinless blocks found in arXiv:2311.11345. Then we recast these blocks in the form of the infinite-mass limit considered in arXiv:2104.13432. Within the light-ray transform framework of arXiv:2104.13432, our block expansion becomes a sum of a discrete spectrum of spinless blocks with integer scaling dimension $\Delta=1+n$ and a continuous spectrum of imaginary-spin blocks with scaling dimension $\Delta=1$.
}

\begin{document}
\maketitle

\section{Introduction}
\label{sec:intro}

In a recent paper~\cite{Fan:2023lky}, here referred to as part I,  we examined the celestial  conformal blocks of   massless scalars.  We took  the simplest 4pt amplitude of the 4d massless $\phi^4$ theory---the contact term. 
After Mellin transform, it gives the corresponding 4pt celestial amplitude, i.e., the conformal correlator of celestial conformal field theory (CCFT)~\footnote{The goal of celestial holography  is to identify the CCFT underlying such celestial amplitudes, and conformal block decomposition is an important step toward finding find the spectrum in this direction. For recent reviews, see Refs.~\cite{Zhu:2026ofh,Ball:2024oqa,Donnay:2023mrd,McLoughlin:2022ljp,Pasterski:2021rjz,Raclariu:2021zjz}}. 
Its conformal cross ratio $z$ is constrained on the real axis by the Dirac delta function $\delta(z-\bar{z})$ originated from 4d kinematics. 
By shadow transform, the cross ratio $z$  is extended to the  complex plane as in standard CFT~\footnote{Besides extending $z$ to the complex plane, another reason for adopting shadow transform comes from a possible connection between adjoint operators and shadow fields, which could relate four-dimensional (asymptotic) shadow wave functions to {\it in\/} and {\it out\/} states of two-dimensional CFT \cite{Fan:2021isc,Sabrina:2017shadow,Crawley:2021ivb,Sharma:2021gcz,Furugori:2023hgv}. Shadow transforms  have been used in celestial OPEs in~\cite{Liu:2026yoh,Himwich:2025bza,Liu:2025voe,Liu:2024vmx}.  Also, the shadow transform already plays an important role in the block decomposition~\cite{Dolan:2011dv,Osborn:2012vt,SimmonsDuffin:2012uy} of standard CFT.}.  
This shadowed correlator looks like a conformal correlator of standard CFT, except that it is written as Appell hypergeometric functions $F_1$.   In fact, it contains three different Appell $F_1$ functions with arguments  $(z,\bar{z})$, $(1-z,1-\bar{z})$ and $(1/z, 1/\bar{z})$ respectively. This makes it hard to perform  the  conformal block decomposition as in standard CFT, which requires us to factorize the correlator into a product of two Gauss hypergeometric functions with arguments of holomorphic $z$ and antiholomorphic $\bar{z}$ respectively. We found that  the analytic continuation of  $F_1$ can be consistently combined with the monodromy projection,  to obtain the conformal blocks. The conformal blocks generally can be projected into eigenspaces with trivial monodromy and nontrivial monodromy respectively.  The analytic continuation of  $F_1$  generates new Appell functions whose arguments  mix $z$ and $\bar{z}$ in a complicated way.  By the method of monodromy projection, we selected the Appell functions corresponding to the trivial monodromy. After  Burchnall-Chaundy expansion~\cite{BURCHNALL1,BURCHNALL2} of Appell $F_1$, we were able to identify conformal blocks of primary fields with conformal dimensions $h=\bar{h}=1+n+i\lambda$, where $n\geq 0$ and $\lambda\in \mathbb{R}$ depends on the 2d conformal channels. They satisfy the crossing symmetry  as expected for standard conformal blocks. 

In standard CFT, the conformal block decomposition typically involves a spectrum of spinning operators. However, the conformal blocks obtained in Part I for the trivial-monodromy sector are spinless, $J=h-\bar h=0$, which is somewhat unsatisfactory. It is natural to guess that the spinning blocks are hidden in the nontrivial-monodromy sector that was projected out in Part I. In this work we resolve this problem by decomposing the blocks in the nontrivial-monodromy sector and obtain the missing spinning blocks.

The Appell-type functions $F_1$ and $G_2$ in the nontrivial-monodromy sector have mixed arguments, which makes a naive application of the Burchnall-Chaundy expansion fail. Instead, we derive new expansions of $F_1$ and $G_2$ that are consistent with the conformal block decomposition. These blocks turn out to carry complex spin. Their conformal dimensions are of the form $h=-n+i\lambda/2$, $\bar h=1+n-i\lambda/2$, where $\lambda\in\mathbb R$ depends on the block. Consequently, all these blocks have scaling dimension $\Delta=1$ and spin $J=h-\bar h=-1-2n+i\lambda$.

Complex spin blocks have already appeared in standard CFT through the analyticity in spin and the light  transform~\cite{Caron-Huot:2017vep,Kravchuk:2018htv,Kologlu:2019mfz}. 
In CCFT, continuous complex spin first appeared in  the  gluon case~\cite{Fan:2021isc} and in the scalar case~ \cite{Atanasov:2021cje}, and  subsequently in other cases~\cite{Sharma:2021gcz,Guevara:2021tvr,Banerjee:2022hgc,Hu:2022syq,De:2022gjn,Jorge-Diaz:2022dmy,Surubaru:2025qhs,Casali:2026epz}.   In the scalar case~ \cite{Atanasov:2021cje},   the complex spin blocks also have the scaling dimension  $\Delta=1$. There the 4pt celestial amplitude of massless scalars with a massive scalar exchange is studied in the Klein space. By analyticity in spin, its conformal partial wave integral contains a continuous spectrum of complex spin, $\Delta=1,  J=-i\lambda$, which is identified with the light-ray transform.
This naturally raises the question of whether the complex spin blocks studied in this paper can likewise be recast as a conformal partial wave integral of the same form as in~\cite{Atanasov:2021cje}, even though the celestial amplitude considered here is different.   We shall show that this is indeed possible: the complex spin blocks with nontrivial monodromy admit a conformal partial wave representation structurally analogous to that of~\cite{Atanasov:2021cje}, up to differences in the detailed prefactors that are expected because the two analyses concern different celestial amplitudes.

The paper is organized as follows. In Section 2, we start from the shadowed correlator derived in part I and discuss its nontrivial monodromy part.  We perform conformal block decomposition of this nontrivial monodromy part and show that they results in blocks with spins.  In Section 3, we recast  the  complex spin blocks  as a conformal partial wave integral of the same form as in~\cite{Atanasov:2021cje}. We conclude with a discussion of complex spin blocks  in Section 4.

Similar to part I,  this paper is heavily loaded with hypergeometric functions and we use their properties in many places. Whenever possible, we list relevant identities, but unfortunately some omissions are unavoidable, therefore we refer the reader to  Ref.\cite{NIST:DLMF} for a complete list of hypergeometric identities used in this paper.

\section{Conformal blocks of nontrivial monodromy}
\label{sec:blocks}

The conformal correlators discussed in part I were obtained from the  4pt contact amplitude  of massless scalars in metric signature $(-+++)$, with conformal dimensions $h_i=\bar{h}_i=\Delta_i/2=(1 + i\lambda_i)/2, \lambda_i\in \mathbb{R}$.
For convenience,  the shadow transform was applied to the third scalar, changing its dimension to $h'_3=\bar{h}'_3=(1-i\lambda_3)/2$.  In the convention of~\cite{DiFrancesco:1997nk}, the shadowed correlator can be written as analogous  2d `channels'  $(12\rightleftharpoons 34)_{\bm{\mathfrak{2}}}$,  $(14\rightleftharpoons 32)_{\bm{\mathfrak{2}}}$ and  $(13\rightleftharpoons 42)_{\bm{\mathfrak{2}}}$, which are given by the following shadow integrals respectively
\begin{align}
	\label{eq:GBlockDef}
	G_{34}^{21}(w,\bar{w}) &=  \displaystyle \int dz  |z|^{i\lambda_1+i\lambda_2} |z-1|^{i\lambda_1+i\lambda_4} ((z-w)(z-\bar{w}))^{-1+i\lambda_3}, \nonumber\\
	G_{32}^{41}(1-w,1-\bar{w}) &=   \displaystyle \int dz  |z|^{i\lambda_1+i\lambda_2} |z-1|^{i\lambda_1+i\lambda_4} ((z-w)(z-\bar{w}))^{-1+i\lambda_3},\nonumber\\
	G_{31}^{24}(\frac{1}{w},\frac{1}{\bar{w}}) &=   (w\bar{w})^{1-i\lambda_3} \displaystyle \int dz  |z|^{i\lambda_1+i\lambda_2} |z-1|^{i\lambda_1+i\lambda_4} ((z-w)(z-\bar{w}))^{-1+i\lambda_3}.
\end{align}
They are different conformal transformations of the same correlator and satisfy the crossing symmetry 
\begin{align}
	\label{eq:crossingSym}
	G_{34}^{21}(w,\bar{w}) =G_{32}^{41}(1-w,1-\bar{w}),\quad  G_{34}^{21}(w,\bar{w}) = \frac{1}{w^{2h_3'} \bar{w}^{2\bar{h}_3'}} G_{31}^{24}(\frac{1}{w},\frac{1}{\bar{w}}).
\end{align}

Note that the argument $w=(z_{12}z_{34})/(z_{13}'z_{24})$  is the new cross ratio of the shadowed correlator with  $z_{13}'\coloneqq z_1-z_3'$.  The integration variable   $z=(z_{12}z_{34})/(z_{13}z_{24})$ is the cross ratio before the shadow transform, constrained to be on the real axis.. And we have \emph{omitted the constant factor} $k_{h_3, \bar{h}_3}  (2\pi)^5\delta(\sum_{i=1}^{4}\lambda_i) g/4$ of the shadowed correlator,  with $ k_{h, \bar{h}}=(-1)^{2(h-\bar{h})}\Gamma(2-2 h)/(\pi \Gamma(2 \bar{h}-1)) $.  The constraint $\sum_{i=1}^{4}\lambda_i=0$ shall be used widely and implicitly in simplifying the blocks. Here we are only interested in the spectrum of blocks, i.e., the conformal dimension of the blocks. Whenever the exact coefficients of the blocks are needed, the omitted constant factor shall be restored.

The correlators of the three 2d channels contain the same integral. The integration domain of $z$ in~\eqref{eq:GBlockDef}  can be divided into three parts $(-\infty, 0)$, $(0,1)$ and $(1,\infty)$, representing contributions to the celestial amplitude  from different 4d scattering kinematics. So we split this integral into these three parts and call them  $I_u, I_t, I_s$ respectively
\begin{align}
	\label{eq:GsblockIstu}
	\displaystyle (\underbrace{\int_{-\infty}^{0}}_{I_u} + \underbrace{\int_{0}^{1}}_{I_t}+\underbrace{\int_{1}^{\infty}}_{I_s} ) dz\, |z|^{i\lambda_1+i\lambda_2} |z-1|^{i\lambda_1+i\lambda_4} ((z-w)(z-\bar{w}))^{-1+i\lambda_3}.    
\end{align}
Then they evaluate into the Appell functions $F_1$ with arguments $w$, $1/w$, $1-w$ respectively,
\begin{align}
	\label{eq:IsF1}
	I_s&=B(1-i\lambda_2-i\lambda_3, 1+i\lambda_2+i\lambda_4)
 F_1(1+i\lambda_2+i\lambda_4, 1-i\lambda_3, 1-i\lambda_3, 2-i\lambda_3+i\lambda_4,  w,\bar{w}), \nonumber\\
	I_t&=B(1-i\lambda_2-i\lambda_3, 1+i\lambda_1+i\lambda_2)
  (w\bar{w})^{-1+i\lambda_3}  F_1(1+i\lambda_1 + i\lambda_2, 1-i\lambda_3, 1-i\lambda_3, 2+i\lambda_1 - i\lambda_3, \frac{1}{w},\frac{1}{\bar{w}}), \nonumber\\
	I_u&= B(1+i\lambda_2 +i\lambda_4, 1+i\lambda_1+i\lambda_2) 
   F_1(1+i\lambda_2 +i\lambda_4, 1-i\lambda_3, 1-i\lambda_3, 2+i\lambda_2 - i\lambda_3, 1-w,1-\bar{w}).
\end{align}
See Appendix~\ref{sec:appendixA} for useful formulas related with $F_1$. 
The block decomposition is to  factorize $I_{s,t,u}$ into a sum of products of two Gauss hypergeometric functions, whose exact form depends on the 2d channels considered.  

For the 2d channel $(12\rightleftharpoons 34)_{\bm{\mathfrak{2}}}$,  it is expanded into a sum of conformal blocks  as
\begin{align}
	\label{eq:GsBlockDef}
	G_{34}^{21}(w,\bar{w}) = I_s + I_t + I_u=\sum_{h,\bar{h}} C_{34}^{21}(h,\bar{h})   K_{34}^{21}[h, \bar{h}] (w,\bar{w}),  
\end{align}
where $C_{34}^{21}(h, \bar{h})$ are constants and each  block associated with a primary field of conformal dimension $(h,\bar h)$ has the form \cite{Osborn:2012vt}
\begin{align}
	\label{eq:OsbornBlock}
	K_{34}^{21}[h, \bar{h}]=\bar{w}^{\bar{h}-\bar{h}'_3-\bar{h}_4}{ }_2 F_1\left(\begin{array}{c}
		\bar{h}-\bar{h}_{12}, \bar{h}+\bar{h}'_{34} \\
		2 \bar{h}
	\end{array}; \bar{w}\right) w^{h-h'_3-h_4}{ }_2 F_1\left(\begin{array}{c}
		h-h_{12}, h+h'_{34} \\
		2 h
	\end{array}; w\right)  
\end{align}
where $h_{12}=h_1-h_2$ and $h'_{34}=h'_3-h_4$ (the notation is adapted into the shadowed dimension).  
For $I_s$ this is done by the  Burchnall-Chaundy expansion~\eqref{eq:F1BCExp} that expands $F_1(w,\bar{w})$ into sums of ${ }_2 F_1(w)\times { }_2 F_1(\bar{w})$. 
For $I_{u,t}$, the arguments of  $F_1$ are $1-w, 1/w$ respectively and a naive expansion does not give the form ${ }_2 F_1(w)\times { }_2 F_1(\bar{w})$ required by the block.  We need  to analytically continue the Appell $F_1$   to change the arguments  from $1-w, 1/w$  to $w$.  New Appell functions are generated during this analytic continuation and some of their arguments mix $w,\bar{w}$ together. 
Such terms of mixed arguments provide an obstacle to the holomorphic-antiholomorphic factorization of blocks. However, these terms of mixed arguments happen to have nontrivial monodromies and the non-mixing terms have trivial monodromy. This reminds us of the  method of monodromy projection~\cite{SimmonsDuffin:2012uy}, where conformal blocks have eigenspaces classified by their monodromies. So in part I, we focused on the trivial monodromy part of the analytic continuation and obtained the  block decomposition as in~\eqref{eq:GsBlockDef}. We find that these block from the  trivial monodromy part are spinless, see Eq.(I.4.18), Eq.(I.5.9) and Eq.(I.5.19) (we add prefix I to equation numbers from part I.).  Where is the blocks with spin? The natural guess is that they are from the nontrivial monodromy part. And this is what we shall show in the following.

\subsection{Nontrivial monodromy part of $G_{34}^{21}$}

For  $G_{34}^{21}$, we analytically continue  $I_t, I_u$ to the region around $w\approx 0$ using~\eqref{eq:F1toOne}~\eqref{eq:F1toInf}  
\begin{align}
	\label{eq:ItF1BlockGood}
	&I_t= B(1-i\lambda_2-i\lambda_3,-1+i\lambda_3-i\lambda_4) F_1\left(1+i\lambda_2+i\lambda_4,1-i\lambda_3,1-i\lambda_3,2-i\lambda_3+i\lambda_4,w,\bar{w}\right)\nonumber\\
	& + B(1+i\lambda_1+i\lambda_2, i\lambda_4) (-w)^{-1+i\lambda_3}(-\bar{w})^{-i\lambda_4} F_1\left(1-i\lambda_3-i\lambda_4,1-i\lambda_3,i\lambda_2+i\lambda_3,1-i\lambda_4,\frac{\bar{w}}{w},\bar{w}\right) \nonumber\\
	& +B(1-i\lambda_3+i\lambda_4, -i\lambda_4) (-w)^{-1+i\lambda_3-i\lambda_4} G_2\left(i\lambda_2+i\lambda_3,1-i\lambda_3,1-i\lambda_3+i\lambda_4,-i\lambda_4,-w,-\frac{\bar{w}}{w}\right)
\end{align}
and
\begin{align}
	\label{eq:IuF1BlockGood}
	&I_u= B(1+i\lambda_2+i\lambda_4,-1+i\lambda_3-i\lambda_4) F_1\left(1+i\lambda_2+i\lambda_4,1-i\lambda_3,1-i\lambda_3,2-i\lambda_3+i\lambda_4,w,\bar{w}\right)\nonumber\\
	& + B(1+i\lambda_1+i\lambda_2, i\lambda_4) (w)^{-1+i\lambda_3}(\bar{w})^{-i\lambda_4} F_1\left(1-i\lambda_3-i\lambda_4,1-i\lambda_3,i\lambda_2+i\lambda_3,1-i\lambda_4,\frac{\bar{w}}{w},\bar{w}\right) \nonumber\\
	& +B(1-i\lambda_3+i\lambda_4, -i\lambda_4) (w)^{-1+i\lambda_3-i\lambda_4} G_2\left(i\lambda_2+i\lambda_3,1-i\lambda_3,1-i\lambda_3+i\lambda_4,-i\lambda_4,-w,-\frac{\bar{w}}{w}\right)
\end{align}
Among these terms, the non-mixing terms $F_1(w,\bar{w})$ have trivial monodromy and  lead to the block decomposition (I.4.18) of part I after combining together with $I_s$. The remaining terms have mixed arguments and are of nontrivial monodromy, which separates into two types defined by $F_1(\bar{w}/w, \bar{w})$ and $G_2(-w,-\bar{w}/w)$ respectively. 

These two types of terms do not factorize under the Burchnall-Chaundy expansion. However, we do find an identity that can factorize them into ${ }_2 F_1(w)\times { }_2 F_1(\bar{w})$ 
\begin{align}
	\label{eq:F1Expansion}
	F_1\left(a , b_1, b_2 , c , \frac{y}{x}, y\right)&=\sum_{m=0}^{\infty} \frac{(a)_{m}(b_1)_m}{(c)_{m} m ! } \left(\frac{y}{x}\right)^m   {}_2F_1(-m,1+b_2-c-m;1-a-2m;x)\nonumber\\
	&\,\times  {}_2F_1(a+m,b_1+b_2+m;1+a+2m;y),\quad a=b_1+c-1,
\end{align}
and 
\begin{align}
		\label{eq:G2Expansion}
	G_2(a_1,a_2,b_1,b_2,-x,-\frac{y}{x})=&\sum_{m=0}^\infty\frac{(a_2)_m(b_1)_m}{(1-b_2)_m\,m!}\left(\frac{\bar{w}}{w}\right)^m   {}_2F_1(a_1-m,b_2-m;1-b_1-2m;x)\nonumber\\
	&\,\times  {}_2F_1(a_2+m,a_1+b_1+m;1+b_1+2m;y). 
\end{align}
The first one is valid only for $a=b_1+c-1$, which happens to be true for the conformal dimensions of celestial massless scalars. The second one is valid generally. To the best of our knowledge, we have not found any place where these identities are mentioned or proved. So we firstly prove  them in the following subsubsection. 

\subsubsection{Proof of the new expansion}

\textbf{[I]:}  Firstly let's prove the expansion of $F_1(y/x, y)$. By the definition of ${}_2F_1$
\begin{align}
{}_2F_1(a,b;c;z)=\sum_n\frac{(a)_n (b)_n}{(c)_n n!}z^n,
\end{align}
the expansion of~\eqref{eq:F1Expansion} is
\begin{align}
&\sum_{m=0}^{\infty} \frac{(a)_{m}(b_1)_m}{(c)_{m} \,m ! } \left(\frac{y}{x}\right)^m   \sum_{k=0}^{\infty} \frac{(-m)_{k} (1+b_2-c-m)_{k} \,x^{k} }{(1-a-2m)_{k} \,k!}  \sum_{n=0}^{\infty} \frac{(a+m)_{n} (b_1+b_2+m)_{n} \,y^{n} }{(1+a+2m)_{n} \,n!}. 
\end{align}
After a change of the summation index $n=q-k, m=p+k$, it is 
\begin{align}
	\sum_{p,q=0}^{\infty} \frac{y^{p+q}}{x^{p}} \sum_{k=0}^{q}\frac{(a)_{p+k}(b_1)_{p+k}}{(c)_{p+k} (p+k) ! }\frac{(-p-k)_k(1+b_2-c-p-k)_k}{(1-a-2p-2k)_k\,k!} \frac{(a+p+k)_{q-k}(b_1+b_2+p+k)_{q-k}}{(1+a+2p+2k)_{q-k}\,(q-k)!} .
\end{align}

These Pochhammer symbols can be simplified as 
\begin{align}
 &(a)_{p+k} = (a)_{p} (a+p)_{k},\, (b_1)_{p+k} =(b_1)_{p} (b_1+p)_{k},\, (c)_{p+k}=(c)_{p} (c+p)_{k}, \nonumber\\
 & (-p-k)_k =(-1)^{k}(p+1)_k,\, (1+b_2-c-p-k)_k = (-1)^{k} (c+p-b_2)_{k}, \nonumber\\
 &(1-a-2p-2k)_k (1+a+2p+2k)_{q-k}=\frac{(-1)^{k} (1+a+2p)_{q} (1+a+2p+q)_{k} (\frac{a}{2}+p)_{k}}{(a+2p)_{k} (1+\frac{a}{2}+p)_{k}} , \nonumber\\
 &(a+p+k)_{q-k} = \frac{(a+p)_{q}}{(a+p)_{k}}, \, (b_1+b_2+p+k)_{q-k} =\frac{(b_1+b_2+p)_{q}}{(b_1+b_2+p)_{k}}.
\end{align}
Substituting these back into the expansion we obtain
\begin{align}
	\sum_{p,q=0}^{\infty} &\frac{1}{p!\,q!\,}\frac{y^{p+q}}{x^{p}}  \frac{(a)_p  (b_1)_p    (a+p)_q (b_1+b_2+p)_q	}{(c)_p  (1+a+2p)_q } \sum_{k=0}^{q} \frac{p!\,q!\,(-1)^k}{(p+k)!k!(q-k)!}	\nonumber\\
	& \times  \frac{ (b_1+p)_k (p+1)_k (c+p-b_2)_k (a+2p)_k(1+\frac{a}{2}+p)_k 	}{ (c+p)_k  (1+a+2p+q)_k (\frac{a}{2}+p)_k  (b_1+b_2+p)_k} .
\end{align}
After simplifying the factorial $(-1)^{k} p! q!/(p+k)! (q-k)! = (-q)_k / (1+p)_k$, the expansion reads as 
\begin{align}
	\label{eq:F1expM1}
	\sum_{p,q=0}^{\infty} & \frac{y^{p+q}}{x^{p}}  \frac{ (a)_p  (b_1)_p    (a+p)_q (b_1+b_2+p)_q	}{p!\,q!\,(c)_p  (1+a+2p)_q } \sum_{k=0}^{q}   \frac{ (b_1+p)_k  (c+p-b_2)_k (a+2p)_k(1+\frac{a}{2}+p)_k  (-q)_k	}{ k! \, (c+p)_k  (1+a+2p+q)_k (\frac{a}{2}+p)_k  (b_1+b_2+p)_k} .
\end{align}

Recall the definition of the hypergeometric function ${}_5F_4$  
\begin{align}
	{ }_5 F_4\left(\begin{array}{c}
		A_1, A_2, A_3, A_4, A_5 \\
		B_1, B_2, B_3, B_4
	\end{array}; z\right) =\sum_{k=0}^{\infty}\frac{(A_1)_k(A_2)_k(A_3)_k(A_4)_k(A_5)_k}{(B_1)_k(B_2)_k(B_3)_k(B_4)_k\, k!}z^k.
\end{align}
We see that the sum over $k$ can be rewritten by  ${}_5F_4$  with  the parameter  $A_5$ being a negative integer and the argument being $z=1$
\begin{align}
\sum_{k=0}^{q}   &\frac{ (b_1+p)_k  (c+p-b_2)_k (a+2p)_k(1+\frac{a}{2}+p)_k  (-q)_k	}{ k! \, (c+p)_k  (1+a+2p+q)_k (\frac{a}{2}+p)_k  (b_1+b_2+p)_k} \nonumber\\
& =	{ }_5 F_4\left(\begin{array}{c}
		a+2p, 1+a/2+p, b_1+p, c+p-b_2, -q \\
		a/2+p, c+p, b_1+b_2+p, 1+a+2p+q
	\end{array}; 1\right).
\end{align}
There is a special value of  ${}_5F_4(z=1)$ called the Rogers–Dougall Very Well-Poised Sum (see (16.4.9) of ~\cite{NIST:DLMF})
\begin{align}
	{ }_5 F_4\left(\begin{array}{c}
		A, A/2+1, B, C, -n \\
		A/2, A-B+1, A-C+1, 1+A+n
	\end{array}; 1\right) =\frac{(1+A)_n(1+A-B-C)_n}{(1+A-B)_n(1+A-C)_n}.
\end{align}
The ${}_5F_4(1)$ in our expansion happens to satisfy this condition, because the Appell $F_1$ of mixing terms satisfy $a=b_1+c-1$~\footnote{This comes from the constraint $\delta(\sum_{i=1}^{4}\lambda_i)$ on conformal dimensions of massless scalars.}. So we have 
\begin{align}
		\label{eq:F1expM2}
	{ }_5 F_4\left(\begin{array}{c}
		a+2p, 1+a/2+p, b_1+p, c+p-b_2, -q \\
		a/2+p, c+p, b_1+b_2+p, 1+a+2p+q
	\end{array}; 1\right) =  \frac{(1+a+2p)_q(b_2)_q}{(c+p)_q(b_1+b_2+p)_q}. 
\end{align} 
Substituting this into ~\eqref{eq:F1expM1} the expansion simplifies as  
\begin{align}
	\sum_{p,q=0}^{\infty}   \frac{y^{p+q}}{x^{p}}  \frac{ (a)_p  (b_1)_p    (a+p)_q   (b_2)_q 	}{p!\,q!\,(c)_p (c+p)_q }= 	\sum_{p,q=0}^{\infty}   \frac{y^{p+q}}{x^{p}}  \frac{ (a)_{p+q}  (b_1)_p       (b_2)_q 	}{p!\,q!\,(c)_{p+q} }=F_1 (a , b_1, b_2 , c , \frac{y}{x}, y),
\end{align}
which is exactly the definition of $F_1(y/x,y)$. So the expansion~\eqref{eq:F1Expansion} is proved.  $\blacksquare$

\textbf{[II]:} Now let's prove the expansion of $G_2(-x,-y/x)$. By definition~\eqref{eq:G2}, the $G_2$ function involves  Pochhammer symbols of negative integers. Using the relation
\begin{align}
(a)_{-k}=\frac{\Gamma(a-k)}{\Gamma(a)} = \frac{1}{(-1)^k (1-a)_k}, \quad k>0
\end{align}
we can keep only  non-negative integers by splitting the sum into $q\geq p$ and $q< p$
\begin{align}
	\label{eq:G2Split} 
		 G_2\left(a_1, a_2, b_1, b_2, -x, -\frac{y}{x}\right)&=\sum_{\substack{p=0}}^{\infty} \sum_{\substack{q=p}}^{\infty} 
		\frac{(a_1)_p (a_2)_q (b_1)_{q-p}}{p! \,q!\, (1-b_2)_{q-p}} x^{p-q}y^q \nonumber\\
		&+ \sum_{\substack{q=0}}^{\infty}\sum_{\substack{p=q+1}}^{\infty} \frac{(a_1)_p (a_2)_q (b_2)_{p-q}}{p!\, q! \,(1-b_1)_{p-q}} x^{p-q}y^q
\end{align}
The expansion of~\eqref{eq:G2Expansion} is
\begin{align}
	\sum_{m=0}^\infty\frac{(a_2)_m(b_1)_m}{(1-b_2)_m\,m!}
	\left(\frac yx\right)^m
	\sum_{k=0}^\infty\frac{(a_1-m)_k(b_2-m)_k\,x^k}{(1-b_1-2m)_k\,k!}
	\sum_{n=0}^\infty\frac{(a_2+m)_n(a_1+b_1+m)_n\,y^n}{(1+b_1+2m)_n\,n!}.
\end{align}
To rewrite the triple series, we use the change of the summation index $p=k+n, q=m+n$. To keep all integers being non-negative, we distinguish the case $q\geq p$ from $q< p$  
\begin{align}
	\begin{dcases*}
q\geq p\Rightarrow\,  r \equiv q -p,\, m=k+r,\, n=p-k,\, 0\leq k \leq p, \\
q< p\Rightarrow\, s \equiv p-q,\, m=k-s,\, n=p-k,\, s\leq k \leq p.
	\end{dcases*}
\end{align}

\textcircled{1} For the case  $q\geq p$, the expansion becomes 
\begin{align}
	&\sum_{p=0}^\infty\sum_{q=p}^\infty\sum_{k=0}^p \frac{x^{p-q} y^q}{(k+r)!\,k!\,(p-k)!}
	\frac{(a_2)_{k+r}(b_1)_{k+r}}{(1-b_2)_{k+r}}
	\frac{(a_1-k-r)_k(b_2-k-r)_k}{(1-b_1-2k-2r)_k } \nonumber \\
	&\hspace{40mm}\times\frac{(a_2+k+r)_{p-k}(a_1+b_1+k+r)_{p-k}}
	{(1+b_1+2k+2r)_{p-k} }.
\end{align}
These Pochhammer symbols can be simplified as
\begin{align}
	&(a_2)_{k+r}=(a_2)_r(a_2+r)_k,\quad	(b_1)_{k+r}=(b_1)_r(b_1+r)_k, \quad (1-b_2)_{k+r}=(1-b_2)_r(1-b_2+r)_k, \nonumber \\
	&(a_1-k-r)_k=(-1)^k(1-a_1+r)_k,\quad (b_2-k-r)_k=(-1)^k(1-b_2+r)_k, \nonumber \\
	&(1-b_1-2k-2r)_k(1+b_1+2k+2r)_{p-k}
	=\frac{(-1)^k(1+b_1+2r)_p(1+b_1+2r+p)_k(\tfrac{b_1}{2}+r)_k}{(b_1+2r)_k(1+\tfrac{b_1}{2}+r)_k}, \nonumber \\
	&(a_2+k+r)_{p-k}=\frac{(a_2+r)_p}{(a_2+r)_k},\quad 	(a_1+b_1+k+r)_{p-k}=\frac{(a_1+b_1+r)_p}{(a_1+b_1+r)_k}. 
\end{align}
Substituting these back into the expansion we obtain
\begin{align}\label{eq:G2expM1}
	&\sum_{p=0}^\infty\sum_{q=p}^\infty  \frac{x^{p-q}\, y^q}{r!\,p!}
	\frac{(a_2)_r \,(a_2+r)_p \,(b_1)_r \,(a_1+b_1+r)_p}{ (1-b_2)_r \,(1+b_1+2r)_p} \nonumber \\
	&\qquad\times\sum_{k=0}^p \frac{(-1)^k r!\,p!}{(k+r)!(p-k)!k!}\,
	\frac{(b_1+r)_k\, (b_1+2r)_k\, (1+\tfrac{b_1}{2}+r)_k\, (1-a_1+r)_k}
	{(\tfrac{b_1}{2}+r)_k\, (a_1+b_1+r)_k\, (1+b_1+2r+p)_k}.
\end{align}
After simplifying the factorial $ (-1)^k r!p!/(k+r)!(p-k)!= (-p)_k/(1+r)_k$, the sum over $k$ simplifies as
\begin{align}
	 &\sum_{k=0}^p \frac{(b_1+r)_k (b_1+2r)_k (1+\tfrac{b_1}{2}+r)_k (1-a_1+r)_k (-p)_k}
	{k!\,(\tfrac{b_1}{2}+r)_k (1+r)_k (a_1+b_1+r)_k (1+b_1+2r+p)_k}\nonumber\\
	&= {}_5F_4\left(\begin{matrix}b_1+2r,\ 1+\tfrac{b_1}{2}+r,\ b_1+r,\ 1-a_1+r,\ -p\\
		\tfrac{b_1}{2}+r,\ 1+r,\ a_1+b_1+r,\ 1+b_1+2r+p\end{matrix};1\right)
	=\frac{(1+b_1+2r)_p(a_1)_p}{(1+r)_p(a_1+b_1+r)_p},
\end{align}
where the RogersDougall Very Well-Poised Sum of $ {}_5F_4(1)$ is used again. 
Substituting this into~\eqref{eq:G2expM1}, we obtain
\begin{align}
	\label{eq:G2final1}
	&\sum_{p=0}^\infty\sum_{q=p}^\infty  \frac{x^{p-q}\, y^q}{r!\,p!}
\frac{(a_2)_r \,(a_2+r)_p \,(b_1)_r \,  (a_1)_p }{ (1-b_2)_r \,  (1+r)_p } =\sum_{p=0}^\infty\sum_{q=p}^\infty  \frac{x^{p-q}\, y^q}{q!\,p!}
	\frac{(a_1)_p (a_2)_q (b_1)_{q-p}}{(1-b_2)_{q-p}} .
\end{align}

\textcircled{2} For the case  $q< p$, the expansion becomes
	\begin{align}
	&\sum_{q=0}^\infty \sum_{p=q+1}^\infty\, \sum_{k=s}^p \frac{x^{p-q}\, y^q}{(k-s)!(p-k)!k!}	
	\frac{(a_2)_{k-s}(b_1)_{k-s}}{(1-b_2)_{k-s} }
	\frac{(a_1+s-k)_k(b_2+s-k)_k}{(1-b_1+2s-2k)_k } \nonumber\\
	&\hspace{40mm}\times
	\frac{(a_2-s+k)_{p-k}(a_1+b_1-s+k)_{p-k}}
	{(1+b_1-2s+2k)_{p-k} }.
\end{align}
By using $l\equiv k-s$, the sum over $k$ can be shifted to start from $0$ instead of $s$
	\begin{align}
	&\sum_{q=0}^\infty \sum_{p=q+1}^\infty\, \sum_{l=0}^{p-s} \frac{x^{p-q}\, y^q}{(l)!(p-s-l)!(l+s)!}	
	\frac{(a_2)_{l}(b_1)_{l}}{(1-b_2)_{l} }
	\frac{(a_1-l)_{l+s}(b_2-l)_{l+s}}{(1-b_1-2l)_{l+s} } \nonumber\\
	&\hspace{40mm}\times
	\frac{(a_2+l)_{p-s-l}(a_1+b_1+l)_{p-s-l}}
	{(1+b_1+2l)_{p-s-l} }.
\end{align}
These Pochhammer symbols can be simplified as
\begin{align}
	&(a_1-l)_{l+s}=(-1)^{l}(1-a_1)_{l}(a_1)_{s},\quad
	(b_2-l)_{l+s}=(-1)^{l}(1-b_2)_{l}(b_2)_{s}, \nonumber\\
	&(1-b_1-2l)_{l+s}(1+b_1+2l)_{p-s-l}
	=\frac{(-1)^{l}(1-b_1)_{s}(1+b_1)_q(1+b_1+q)_{l}(\tfrac{b_1}{2})_{l}}
	{(b_1-s)_{l}(1+\tfrac{b_1}{2})_{l}},\\
	&(a_2+l)_{p-s-l}=\frac{(a_2)_q}{(a_2)_{l}},\quad
	(a_1+b_1+l)_{p-s-l}=\frac{(a_1+b_1)_q}{(a_1+b_1)_{l}}.\nonumber
\end{align}
Substituting these back into the expansion we obtain
\begin{align}
	&\sum_{q=0}^\infty \sum_{p=q+1}^\infty  \frac{x^{p-q}  y^q (a_1)_{s}(b_2)_{s}(a_2)_q(a_1+b_1)_q}{s! p! (1-b_1)_{s}(1+b_1)_q}	  \sum_{l=0}^{p-s} \frac{(-1)^{l}(s)!\,p! (b_1)_{l}(1+\tfrac{b_1}{2})_{l}(b_1-s)_{l}(1-a_1)_{l}}{(l+s)!(p-s-l)!(l)! (\tfrac{b_1}{2})_{l}(a_1+b_1)_{l}(1+b_1+q)_{l}} .
\end{align}
After simplifying the factorial $ (-1)^{l}(s)!p!/(l+s)!(p-s-l)!=(-1)^s (-p)_s (-q)_l /(1+s)_l$, the expansion reads
\begin{align}
	\label{eq:G2expM2}
	&\sum_{q=0}^\infty \sum_{p=q+1}^\infty  \frac{(-1)^{s}x^{p-q}  y^q (a_1)_{s}(b_2)_{s}(a_2)_q(a_1+b_1)_q (-p)_s}{s! p! (1-b_1)_{s}(1+b_1)_q}	  \sum_{l=0}^{p-s} \frac{(-q)_l (b_1)_{l}(1+\tfrac{b_1}{2})_{l}(b_1-s)_{l}(1-a_1)_{l}}{l! (1+s)_l(\tfrac{b_1}{2})_{l}(a_1+b_1)_{l}(1+b_1+q)_{l}}.
\end{align}
By the RogersDougall Very Well-Poised Sum of $ {}_5F_4(1)$, the sum over $l$ simplifies as 
\begin{align}
&\sum_{l=0}^{p-s} \frac{(-q)_l (b_1)_{l}(1+\tfrac{b_1}{2})_{l}(b_1-s)_{l}(1-a_1)_{l}}{l! (1+s)_l(\tfrac{b_1}{2})_{l}(a_1+b_1)_{l}(1+b_1+q)_{l}} \nonumber\\
&=	{}_5F_4\left(\begin{matrix}b_1,\ 1+\tfrac{b_1}{2},\ b_1-s,\ 1-a_1,\ -q\\
		\tfrac{b_1}{2},\ 1+s,\ a_1+b_1,\ 1+b_1+q\end{matrix};1\right)
	=\frac{(1+b_1)_q(a_1+s)_q}{(1+s)_q(a_1+b_1)_q}.
\end{align}
Substituting this into~\eqref{eq:G2expM2}, we obtain
\begin{align}
	\label{eq:G2final2}
\sum_{q=0}^\infty \sum_{p=q+1}^\infty  \frac{(-1)^{s}x^{p-q}  y^q (a_1)_{s}(b_2)_{s}(a_2)_q (-p)_s(a_1+s)_q }{s! p! (1-b_1)_{s} (1+s)_q} 	=\sum_{q=0}^\infty \sum_{p=q+1}^\infty  \frac{ x^{p-q}  y^q (a_1)_{p}(a_2)_q(b_2)_{p-q} }{q! p! (1-b_1)_{p-q}  } .
\end{align}
A sum of~\eqref{eq:G2final1} and~\eqref{eq:G2final2} of the   two cases \textcircled{1} \textcircled{2} gives
\begin{align}
\sum_{p=0}^\infty\sum_{q=p}^\infty  \frac{x^{p-q}\, y^q}{q!\,p!}
\frac{(a_1)_p (a_2)_q (b_1)_{q-p}}{(1-b_2)_{q-p}}   +\sum_{q=0}^\infty \sum_{p=q+1}^\infty  \frac{ x^{p-q}  y^q (a_1)_{p}(a_2)_q(b_2)_{p-q} }{q! p! (1-b_1)_{p-q}  },
\end{align}
which is exactly the splitting series of $G_2(-x,-y/x)$ ~\eqref{eq:G2Split}. This proves the expansion ~\eqref{eq:G2Expansion} . $\blacksquare$
 
\subsubsection{Blocks}

Now we can discuss the block decomposition of the mixing terms using the expansions~\eqref{eq:F1Expansion}~\eqref{eq:G2Expansion}. Combined with the  powers of $w,\bar{w}$, the mixing term  $F_1(\bar{w}/w, \bar{w})$ factorizes as 
\begin{align}
	 &(w)^{-1+i\lambda_3}(\bar{w})^{-i\lambda_4} F_1\left(1-i\lambda_3-i\lambda_4,1-i\lambda_3,i\lambda_2+i\lambda_3,1-i\lambda_4,\frac{\bar{w}}{w},\bar{w}\right)=   \sum_{n=0}^\infty {\frac{(1+i\lambda_1+i\lambda_2)_n(1-i\lambda_3)_n}{(1-i\lambda_4)_n\,n!}}\nonumber\\
	 &\times w^{-1+i\lambda_3-n}  {}_{2}F_1\left({-n-i\lambda_1,-n \atop -2n+i\lambda_3+i\lambda_4};w\right)
	 \bar{w}^{-i\lambda_4+n}  {}_{2}F_1\left({1+n+i\lambda_2,1+n+i\lambda_1+i\lambda_2 \atop 2+2n-i\lambda_3-i\lambda_4};\bar{w}\right) \nonumber\\
	 &=\sum_{n=0}^\infty \frac{(1+i\lambda_1+i\lambda_2)_n(1-i\lambda_3)_n}{(1-i\lambda_4)_n\, n!}K^{21}_{34}[h^F_n,\bar{h}^F_n](w,\bar{w}),
\end{align}
where the blocks are of complex spin and have conformal dimensions
\begin{align}
	\label{eq:hF}
	h^F_n=\frac{i\lambda_3}{2}+\frac{i\lambda_4}{2}-n\quad ,\quad\bar{h}^F_n=1-\frac{i\lambda_3}{2}-\frac{i\lambda_4}{2}+n
\end{align}
Similarly the mixing term   $G_2(-w,-\bar{w}/w)$ factorizes as 
\begin{align}
	&(w)^{-1+i\lambda_3-i\lambda_4}G_2\left(i\lambda_2+i\lambda_3,1-i\lambda_3,1-i\lambda_3+i\lambda_4,-i\lambda_4,-w,-\frac{\bar{w}}{w}\right) = \sum_{n=0}^\infty {\frac{(1-i\lambda_3+i\lambda_4)_n(1-i\lambda_3)_n}{(1+i\lambda_4)_n\,n!}}\nonumber\\
	&\times w^{-1+i\lambda_3-i\lambda_4-n}  {}_{2}F_1\left({-n+i\lambda_2+i\lambda_3,-n-i\lambda_4 \atop -2n+i\lambda_3-i\lambda_4};w\right)
	\bar{w}^{n}  {}_{2}F_1\left({1+n+i\lambda_2+i\lambda_4,1+n-i\lambda_3 \atop 2+2n-i\lambda_3+i\lambda_4};\bar{w}\right) \nonumber\\
	&=\sum_{n=0}^{\infty} \frac{(1-i\lambda_3+i\lambda_4)_n(1-i\lambda_3)_n}{(1+i\lambda_4)_n\,n!}K^{21}_{34}[h^G_n,\bar{h}^G_n](w,\bar{w}),
\end{align}
with the blocks  of complex spin and  of conformal dimensions
\begin{align}
	\label{eq:hG}
	h^G_n=\frac{i\lambda_3}{2}-\frac{i\lambda_4}{2}-n\quad ,\quad\bar{h}^G_n=1-\frac{i\lambda_3}{2}+\frac{i\lambda_4}{2}+n
\end{align}

Collecting things together,  the nontrivial monodromy part of  $G_{34}^{21}$ coming from analytic continuation of $I_t, I_u$~\eqref{eq:ItF1BlockGood}~\eqref{eq:IuF1BlockGood} can be expanded into blocks of complex spin 
\begin{align}
	\label{eq:2dSblocksNM}
&G_{34NM}^{21}=(1-(-1)^{i\lambda_3-i\lambda_4} ) \Bigg(B(1+i\lambda_1+i\lambda_2, i\lambda_4)\sum_{n=0}^\infty  A^F(n) K^{21}_{34}[h^F_n,\bar{h}^F_n](w,\bar{w}) \nonumber \\
	&+B(1-i\lambda_3+i\lambda_4, -i\lambda_4)\sum_{n=0}^{\infty} A^G(n) K^{21}_{34}[h^G_n,\bar{h}^G_n](w,\bar{w})\Bigg),
\end{align}
with the coefficients 
\begin{align}
	A^F(n)\equiv\frac{(1+i\lambda_1+i\lambda_2)_n(1-i\lambda_3)_n}{(1-i\lambda_4)_n\, n!}, \, A^{G}(n)\equiv  \frac{(1-i\lambda_3+i\lambda_4)_n(1-i\lambda_3)_n}{(1+i\lambda_4)_n\,n!}.
\end{align}
The subscript $G_{34NM}^{21}$ means only the nontrivial monodromy part. The phase factor  arising from  $I_t$ simplifies by assuming that $w$ and $\bar w$ are continued in the same way.

\subsection{Nontrivial monodromy part of $G_{32}^{41}$}

For the 2d channel $(14\rightleftharpoons 32)_{\bm{\mathfrak{2}}}$,  the conformal block decomposition  is given by the following sum 
\begin{align}
	G_{32}^{41}(1-w,1-\bar{w})  = I_s + I_t + I_u =\sum_{h,\bar{h}} C_{32}^{41}(h,\bar{h})  K_{32}^{41}[h, \bar{h}] (1-w,1-\bar{w}),  
\end{align}
where $C_{32}^{41}(h, \bar{h})$ are constants. Each conformal block of a primary field with conformal dimension $(h,\bar h)$ has the form
\begin{align}
	\label{eq:OsbornBlockU}
	K_{32}^{41}[h, \bar{h}]=(1-\bar{w})^{\bar{h}-\bar{h}'_3-\bar{h}_2}{ }_2 F_1\left(\begin{array}{c}
		\bar{h}-\bar{h}_{14}, \bar{h}+\bar{h}'_{32} \\
		2 \bar{h}
	\end{array}; 1- \bar{w}\right) (1-w)^{h-h'_3-h_2}{ }_2 F_1\left(\begin{array}{c}
		h-h_{14}, h+h'_{32} \\
		2 h
	\end{array}; 1- w\right)  
\end{align}
where $h_{14}=h_1-h_4$ and $h'_{32}=h'_3-h_2$.  

The integral $I_u$ can directly be decomposed into $ K_{32}^{41}(1-w,1-\bar{w})$ using the Burchnall-Chaundy expansion. For the integral $I_{s,t}$, the Burchnall-Chaundy expansion does not give the blocks. Again we need to analytically continue  them to the region around $w\approx 1$.  Applying ~\eqref{eq:F1toOne} on $I_s$   gives
\begin{align}
	\label{eq:2dUIsBlocks}
	&I_s= B(1+i\lambda_2+i\lambda_4,-1-i\lambda_2+i\lambda_3) F_1\left(1+i\lambda_2+i\lambda_4,1-i\lambda_3,1-i\lambda_3,2+i\lambda_2-i\lambda_3,1-w,1-\bar{w}\right)\nonumber\\
	& + B(1-i\lambda_2-i\lambda_3, i\lambda_2) (1-w)^{-1+i\lambda_3}(1-\bar{w})^{-i\lambda_2} F_1(1-i\lambda_2-i\lambda_3,1-i\lambda_3,i\lambda_3+i\lambda_4,1-i\lambda_2,\frac{1-\bar{w}}{1-w},1-\bar{w}) \nonumber\\
	& +B(1+i\lambda_2-i\lambda_3, -i\lambda_2) (1-w)^{-1-i\lambda_2+i\lambda_3} G_2(i\lambda_3+i\lambda_4,1-i\lambda_3,1+i\lambda_2-i\lambda_3,-i\lambda_2,-(1-w),-\frac{1-\bar{w}}{1-w}).
\end{align}
Applying ~\eqref{eq:ItUchannel} and ~\eqref{eq:F1toInf} on  $I_t$ gives
\begin{align}
	\label{eq:2dUItBlocks}
	I_t&= B(1+i\lambda_1+i\lambda_2,-1-i\lambda_2+i\lambda_3) F_1\left(1+i\lambda_2+i\lambda_4,1-i\lambda_3,1-i\lambda_3,2+i\lambda_2-i\lambda_3,1-w,1-\bar{w}\right)\nonumber\\
	& + B(1-i\lambda_2-i\lambda_3, i\lambda_2) (-(1-w))^{-1+i\lambda_3}(-(1-\bar{w}))^{-i\lambda_2} \nonumber\\
	&{\quad\quad} \times F_1\left(1-i\lambda_2-i\lambda_3,1-i\lambda_3,i\lambda_3+i\lambda_4,1-i\lambda_2,\frac{1-\bar{w}}{1-w},1-\bar{w}\right) \nonumber\\
	& +B(1+i\lambda_2-i\lambda_3, -i\lambda_2) (-(1-w))^{-1-i\lambda_2+i\lambda_3} \nonumber\\
	&{\quad\quad}\times G_2\left(i\lambda_3+i\lambda_4,1-i\lambda_3,1+i\lambda_2-i\lambda_3,-i\lambda_2,-(1-w),-\frac{1-\bar{w}}{1-w}\right).
\end{align}
Among these terms, the non-mixing terms $F_1(1-w,1-\bar{w})$ have trivial monodromy and  lead to the block decomposition (I.5.9) of part I after combining together with $I_u$. The remaining terms have mixed arguments and are of nontrivial monodromy, which separates into two types defined by $F_1(\tfrac{1-\bar{w}}{1-w},1-\bar{w})$ and $G_2(-(1-w),-\tfrac{1-\bar{w}}{1-w})$ respectively.  
They can also be expanded by  ~\eqref{eq:F1Expansion} and \eqref{eq:G2Expansion} into blocks. 
For $F_1(\tfrac{1-\bar{w}}{1-w},1-\bar{w})$, we have 
\begin{align}
	&  (1-w)^{-1+i\lambda_3}(1-\bar{w})^{-i\lambda_2} F_1(1-i\lambda_2-i\lambda_3,1-i\lambda_3,i\lambda_3+i\lambda_4,1-i\lambda_2,\frac{1-\bar{w}}{1-w},1-\bar{w}) \nonumber\\
	&=   \sum_{n=0}^\infty {\frac{(1-i\lambda_2-i\lambda_3)_n (1-i\lambda_3)_n}{(1-i\lambda_2)_n\,n!}} (1-w)^{-1+i\lambda_3-n}  {}_{2}F_1\left({-n-i\lambda_1,-n \atop -2n+i\lambda_2+i\lambda_3};1-w\right) \nonumber\\
	&\times
(1-\bar{w})^{-i\lambda_2+n}  {}_{2}F_1\left({1+n-i\lambda_2-i\lambda_3,1+n+i\lambda_4\atop 2+2n-i\lambda_2-i\lambda_3};1-\bar{w}\right) \nonumber\\
	&= \sum_{n=0}^\infty \frac{(1-i\lambda_2-i\lambda_3)_n(1-i\lambda_3)_n}{(1-i\lambda_2)_n\, n!}K^{41}_{32}[h^F_n,\bar{h}^F_n](1-w,1-\bar{w}),
\end{align}
where the blocks are of complex spin and have conformal dimensions
\begin{align}
	h^F_n=\frac{i\lambda_3}{2}+\frac{i\lambda_2}{2}-n\quad ,\quad\bar{h}^F_n=1-\frac{i\lambda_3}{2}-\frac{i\lambda_2}{2}+n.
\end{align}
And for  $G_2(-(1-w),-\tfrac{1-\bar{w}}{1-w})$, we have 
\begin{align}
	& (1-w)^{-1-i\lambda_2+i\lambda_3} G_2(i\lambda_3+i\lambda_4,1-i\lambda_3,1+i\lambda_2-i\lambda_3,-i\lambda_2,-(1-w),-\frac{1-\bar{w}}{1-w}) \nonumber\\
	&=   \sum_{n=0}^\infty {\frac{(1 -i\lambda_3)_n (1+i\lambda_2 -i\lambda_3)_n}{(1+i\lambda_2)_n\,n!}} (1-w)^{-1-i\lambda_2 +i\lambda_3-n}  {}_{2}F_1\left({-n-i\lambda_2,-n+i\lambda_3+i\lambda_4 \atop -2n-i\lambda_2+i\lambda_3};1-w\right) \nonumber\\
	&\times
	(1-\bar{w})^{ n}  {}_{2}F_1\left({1+n-i\lambda_3,1+n+i\lambda_2+i\lambda_4\atop 2+2n+i\lambda_2-i\lambda_3};1-\bar{w}\right) \nonumber\\
	&= \sum_{n=0}^{\infty} \frac{(1+i\lambda_2-i\lambda_3)_n(1-i\lambda_3)_n}{(1+i\lambda_2)_n\,n!}K^{41}_{32}[h^G_n,\bar{h}^G_n](1-w,1-\bar{w}),
\end{align}
with the blocks  of complex spin and  of conformal dimensions
\begin{align}
	h^G_n=\frac{i\lambda_3}{2}-\frac{i\lambda_2}{2}-n\quad ,\quad\bar{h}^G_n=1-\frac{i\lambda_3}{2}+\frac{i\lambda_2}{2}+n.
\end{align}

Collecting things together,  the nontrivial monodromy part of   $G_{32}^{41}$ coming from analytic continuation of $I_s, I_t$~\eqref{eq:2dUIsBlocks}~\eqref{eq:2dUItBlocks} can be expanded into blocks of complex spin 
\begin{align}
&	G^{41}_{32NM} = \left(1-(-1)^{-i\lambda_2+i\lambda_3} \right) \Bigg( B(1-i\lambda_2-i\lambda_3, i\lambda_2)\sum_{n=0}^\infty  C^F(n) \, K^{41}_{32}[h^F_n,\bar{h}^F_n](1-w,1-\bar{w}) \nonumber \\
&+B(1+i\lambda_2-i\lambda_3, -i\lambda_2)\sum_{n=0}^{\infty} C^G(n) \, K^{41}_{32}[h^G_n,\bar{h}^G_n](1-w,1-\bar{w})\Bigg),
\end{align}
with the coefficients 
\begin{align}
C^F(n)\equiv \frac{(1-i\lambda_2-i\lambda_3)_n(1-i\lambda_3)_n}{(1-i\lambda_2)_n\, n!}, \, C^{G}(n)\equiv  \frac{(1+i\lambda_2-i\lambda_3)_n(1-i\lambda_3)_n}{(1+i\lambda_2)_n\,n!}.
\end{align}
Similar to the previous case,  the phase factor  from $I_t$ is kept here. 
It is easy to see that the conformal dimensions of blocks, their coefficients and the phase factors between   $G_{34}^{21}(w,\bar{w})$ and $G_{32}^{41}(1-w,1-\bar{w})$  are related by switching  $2 \leftrightarrow 4$ and $w \leftrightarrow 1-w, \bar{w}\leftrightarrow 1-\bar{w}$, as expected by the crossing symmetry of detailed blocks.

\subsection{Nontrivial monodromy part of $G_{31}^{24}$}

For the 2d channel $(13\rightleftharpoons 42)_{\bm{\mathfrak{2}}}$,  the conformal block decomposition  is given by the following sum 
\begin{align}
	G_{31}^{24}(\frac{1}{w},\frac{1}{\bar{w}})=(w\bar{w})^{1-i\lambda_3} ( I_s + I_u + I_t) = \sum_{h,\bar{h}} C_{31}^{24}(h,\bar{h})   K_{31}^{24}[h, \bar{h}] (\frac{1}{w},\frac{1}{\bar{w}}),  
\end{align}
where $C_{31}^{24}(h, \bar{h})$ are constants.
Each conformal block of a primary field with conformal dimension $(h,\bar h)$ has the form
\begin{align}
	\label{eq:OsbornBlockT}
	K_{31}^{24}[h, \bar{h}]=(\frac{1}{\bar{w}})^{\bar{h}-\bar{h}'_3-\bar{h}_1}{ }_2 F_1\left(\begin{array}{c}
		\bar{h}-\bar{h}_{42}, \bar{h}+\bar{h}'_{31} \\
		2 \bar{h}
	\end{array}; \frac{1}{\bar{w}}\right) ( \frac{1}{w})^{h-h'_3-h_1}{ }_2 F_1\left(\begin{array}{c}
		h-h_{42}, h+h'_{31} \\
		2 h
	\end{array}; \frac{1}{w}\right)  
\end{align}
where $h_{42}=h_4-h_2$ and $h'_{31}=h'_3-h_1$.

The integral $I_t$ can directly be decomposed into $K_{31}^{24} (\frac{1}{w},\frac{1}{\bar{w}})$ using the Burchnall-Chaundy expansion. For the integral $I_{s,u}$, the Burchnall-Chaundy expansion does not give the blocks. Again we need to analytically continue  them to the region around $1/w\approx 0$. Applying ~\eqref{eq:F1toInf} on $I_s$ gives
\begin{align}
	\label{eq:2dTIsBlocks}
	&(w\bar{w})^{1-i\lambda_3}I_s= B(1-i\lambda_2-i\lambda_3,-1-i\lambda_1+i\lambda_3) F_1\left(1+i\lambda_1+i\lambda_2,1-i\lambda_3,1-i\lambda_3,2+i\lambda_1-i\lambda_3,\frac{1}{w},\frac{1}{\bar{w}}\right)\nonumber\\
	& + B(1-i\lambda_1-i\lambda_3, i\lambda_1) \left(-\frac{1}{w}\right)^{-1+i\lambda_3}\left(-\frac{1}{\bar{w}}\right)^{-i\lambda_1} F_1\left(1+i\lambda_2+i\lambda_4,1-i\lambda_3,i\lambda_2+i\lambda_3,1-i\lambda_1,\frac{w}{\bar{w}},\frac{1}{\bar{w}}\right) \nonumber\\
	& +B(1+i\lambda_1-i\lambda_3, -i\lambda_1) \left(-\frac{1}{w}\right)^{-1-i\lambda_1+i\lambda_3} G_2\left(i\lambda_2+i\lambda_3,1-i\lambda_3,1+i\lambda_1-i\lambda_3,-i\lambda_1,-\frac{1}{w},-\frac{w}{\bar{w}}\right).
\end{align}
Applying ~\eqref{eq:IuTchannel} and ~\eqref{eq:F1toOne} on $I_u$ give
\begin{align}
	\label{eq:2dTIuBlocks}
	&(w\bar{w})^{1-i\lambda_3}I_u= B(1+i\lambda_1+i\lambda_2,-1-i\lambda_1+i\lambda_3) F_1\left(1+i\lambda_1+i\lambda_2,1-i\lambda_3,1-i\lambda_3,2+i\lambda_1-i\lambda_3,\frac{1}{w},\frac{1}{\bar{w}}\right)\nonumber\\
	& + B(1-i\lambda_1-i\lambda_3, i\lambda_1) \left(\frac{1}{w}\right)^{-1+i\lambda_3}\left(\frac{1}{\bar{w}}\right)^{-i\lambda_1} F_1\left(1+i\lambda_2+i\lambda_4,1-i\lambda_3,i\lambda_2+i\lambda_3,1-i\lambda_1,\frac{w}{\bar{w}},\frac{1}{\bar{w}}\right) \nonumber\\
	& +B(1+i\lambda_1-i\lambda_3, -i\lambda_1) \left(\frac{1}{w}\right)^{-1-i\lambda_1+i\lambda_3} G_2\left(i\lambda_2+i\lambda_3,1-i\lambda_3,1+i\lambda_1-i\lambda_3,-i\lambda_1,-\frac{1}{w},-\frac{w}{\bar{w}}\right)
\end{align}
Among these terms, the non-mixing terms $F_1(1/w,1/\bar{w})$ have trivial monodromy and  lead to the block decomposition (I.5.19) of part I after combining together with $I_t$. The remaining terms have mixed arguments and are of nontrivial monodromy, which separates into two types defined by $F_1(w/\bar{w} , 1/\bar{w})$ and $G_2(-1/w,-w/\bar{w})$ respectively. 
Again they can  be expanded by  ~\eqref{eq:F1Expansion} and \eqref{eq:G2Expansion} into blocks. 
For $F_1(w/\bar{w} , 1/\bar{w})$, we have 
\begin{align}
	& \left(\frac{1}{w}\right)^{-1+i\lambda_3}\left(\frac{1}{\bar{w}}\right)^{-i\lambda_1} F_1\left(1+i\lambda_2+i\lambda_4,1-i\lambda_3,i\lambda_2+i\lambda_3,1-i\lambda_1,\frac{w}{\bar{w}},\frac{1}{\bar{w}}\right) \nonumber\\
	&=   \sum_{n=0}^\infty {\frac{(1+i\lambda_2+i\lambda_4)_n (1-i\lambda_3)_n}{(1-i\lambda_1)_n\,n!}} (\frac{1}{w})^{-1+i\lambda_3-n}  {}_{2}F_1\left({-n-i\lambda_4,-n \atop -2n-i\lambda_2-i\lambda_4};\frac{1}{w}\right) \nonumber\\
	&\times
	(\frac{1}{\bar{w}})^{-i\lambda_1+n}  {}_{2}F_1\left({1+n+i\lambda_2+i\lambda_4,1+n+i\lambda_2\atop 2+2n+i\lambda_2+i\lambda_4};\frac{1}{\bar{w}}\right) \nonumber\\
	&= \sum_{n=0}^\infty \frac{(1+i\lambda_2+i\lambda_4)_n(1-i\lambda_3)_n}{(1-i\lambda_1)_n\, n!}K^{24}_{31}[h^F_n,\bar{h}^F_n]\left(\frac{1}{w},\frac{1}{\bar{w}}\right),
\end{align}
with the blocks  of complex spin and  of conformal dimensions
\begin{align}
	h^F_n=\frac{i\lambda_3}{2}+\frac{i\lambda_1}{2}-n\quad ,\quad\bar{h}^F_n=1-\frac{i\lambda_3}{2}-\frac{i\lambda_1}{2}+n.
\end{align}
And for  $G_2(-1/w,-w/\bar{w})$, we have 
\begin{align}
	&  \left(\frac{1}{w}\right)^{-1-i\lambda_1+i\lambda_3} G_2\left(i\lambda_2+i\lambda_3,1-i\lambda_3,1+i\lambda_1-i\lambda_3,-i\lambda_1,-\frac{1}{w},-\frac{w}{\bar{w}}\right) \nonumber \\
	&=   \sum_{n=0}^\infty {\frac{(1+i\lambda_1-i\lambda_3)_n (1-i\lambda_3)_n}{(1+i\lambda_1)_n\,n!}} (\frac{1}{w})^{-1-n-i\lambda_1+i\lambda_3}  {}_{2}F_1\left({-n-i\lambda_1,-n+i\lambda_2+i\lambda_3 \atop -2n-i\lambda_1+i\lambda_3};\frac{1}{w}\right) \nonumber\\
	&\times
	(\frac{1}{\bar{w}})^{ n}  {}_{2}F_1\left({1+n+i\lambda_1+i\lambda_2,1+n-i\lambda_3\atop 2+2n+i\lambda_1-i\lambda_3};\frac{1}{\bar{w}}\right) \nonumber\\
	&= \sum_{n=0}^{\infty} \frac{(1+i\lambda_1-i\lambda_3)_n(1-i\lambda_3)_n}{(1+i\lambda_1)_n\,n!}K^{24}_{31}[h^G_n,\bar{h}^G_n]\left(\frac{1}{w},\frac{1}{\bar{w}}\right)
\end{align}
with the blocks  of complex spin and  of conformal dimensions
\begin{align}
	h^G_n=\frac{i\lambda_3}{2}-\frac{i\lambda_1}{2}-n\quad ,\quad\bar{h}^G_n=1-\frac{i\lambda_3}{2}+\frac{i\lambda_1}{2}+n.
\end{align}

Collecting things together,  the nontrivial monodromy part of   $G_{31}^{24}$  coming from analytic continuation of $I_s, I_u$~\eqref{eq:2dTIsBlocks}~\eqref{eq:2dTIuBlocks} can be expanded into blocks of complex spin 
\begin{align}
	&G^{24}_{31NM} =  \left(1-(-1)^{-i\lambda_1+i\lambda_3} \right) \Bigg( B(1-i\lambda_1-i\lambda_3, i\lambda_1)\sum_{n=0}^\infty D^F(n)\, K^{24}_{31}[h^F_n,\bar{h}^F_n](1/w,1/\bar{w}) \nonumber \\
	&+ B(1+i\lambda_1-i\lambda_3, -i\lambda_1)\sum_{n=0}^{\infty} D^{G}(n)\,  K^{24}_{31}[h^G_n,\bar{h}^G_n](1/w,1/\bar{w})\Bigg),
\end{align}
with the coefficients 
\begin{align}
	D^F(n)\equiv  \frac{(1+i\lambda_2+i\lambda_4)_n(1-i\lambda_3)_n}{(1-i\lambda_1)_n\, n!}, \, D^{G}(n)\equiv  \frac{(1+i\lambda_1-i\lambda_3)_n(1-i\lambda_3)_n}{(1+i\lambda_1)_n\,n!}.
\end{align}
Similar to the previous case,  the phase factor  from $I_s$ is kept here.  
Again, the conformal dimensions of blocks, their coefficients and the phase factors between   the blocks $G_{34}^{21}(w,\bar{w})$ and $G_{31}^{24}(\frac{1}{w},\frac{1}{\bar{w}})$ are related by switching $1 \leftrightarrow 4$ and $w \leftrightarrow 1/w, \bar{w}\leftrightarrow 1/\bar{w}$, as expected by the crossing symmetry of detailed blocks.

\section{ Light transform}

As shown above, all blocks obtained in the nontrivial-monodromy sector carry complex spin $J=-1-2n +i\lambda, \lambda\in\mathbb{R}$ and the same scaling dimension $\Delta=1$. A similar situation arises in the study of celestial scalars in~\cite{Atanasov:2021cje}, where the 4pt celestial amplitude of massless scalars with a massive scalar exchange is analyzed directly in Klein space. Its conformal partial wave expansion contains a continuous spectrum of complex spin with $\Delta=1$, which is identified with the physics of light transform. Here we study different amplitudes and employ a different method for the block decomposition, yet we obtain similar complex-spin blocks with $\Delta=1$, albeit with different spin values. It is therefore natural to ask whether the two are related. In this section, we show that this is indeed the case by recasting our blocks in the light-ray transform framework of~\cite{Atanasov:2021cje}. 

We begin by briefly recalling the light transform. In a generic conformal field theory, the light transform of a conformal primary operator  is an integral along a light ray. In $1+1$ dimensions there are two null directions, which are the $z$ and $\bar z$ directions. For a spin-zero operator, the light transforms are therefore the holomorphic and antiholomorphic integrals 
\begin{align}
	\mathbf{L}_+[\phi_\Delta](z,\bar{z})=\int_{-\infty}^{\infty}dz'\frac{1}{(z'-z)^{2-\Delta}}\phi_\Delta(z',\bar{z})\nonumber \\
	\mathbf{L}_-[\phi_\Delta](z,\bar{z})=\int_{-\infty}^{\infty}d\bar{z}'\frac{1}{(\bar{z}'-\bar{z})^{2-\Delta}}\phi_\Delta(z,\bar{z}').
\end{align}
 A scalar on the principal series has $\Delta=1+i\lambda$ and $J=0$. Its light transform maps $(\Delta,J)\to(1-J,1-\Delta)$. After the transform, the operator has the scaling dimension $\Delta=1$ and the spin $J=-i\lambda$ being a pure imaginary number. 
 These quantum numbers agree with those of the continuous spectrum found in~\cite{Atanasov:2021cje}, so the continuous spectrum there is naturally explained in terms of light-ray operators. At first sight, our spin values   $J=-1-2n+i\lambda$ are not purely imaginary. We will see, however, that after recasting in the light-ray transform framework of~\cite{Atanasov:2021cje}, the continuum has the spin expected from the light transform.

Now, let us focus on the nontrivial-monodromy sector $G_{34NM}^{21}$ of the 2d `channels'  $(12\rightleftharpoons 34)_{\bm{\mathfrak{2}}}$ as an example.  For simplicity, we drop the phase factor in what follows. We can now rewrite its blocks~\eqref{eq:2dSblocksNM} in the light-ray transform framework of~\cite{Atanasov:2021cje} as
\begin{align}
	\label{eq:2dSLT}
	G_{34NM}^{21}&= B(1+i\lambda_1+i\lambda_2, i\lambda_4)\sum_{n=0}^\infty A^F(n) K^{21}_{34}[h^F_n,\bar{h}^F_n](w,\bar{w}) \nonumber \\
	&\quad +B(1-i\lambda_3+i\lambda_4, -i\lambda_4)\sum_{n=0}^{\infty} A^G(n) K^{21}_{34}[h^G_n,\bar{h}^G_n](w,\bar{w}) \nonumber\\
	&=  \sum_{n=1}^\infty {\frac{(-1)^{n}(\frac{1-n}{2}-h_{12})_n(\frac{1-n}{2}+h'_{34})_n}{2(n-1)!\,n!}} M\left(\frac{n}{2}\right)\,K^{21}_{34}\left[ \frac{1+n}{2},\frac{1+n}{2}\right] (w,\bar{w}) \nonumber \\
	&\quad +	\int_{i\mathbb{R}}\frac{d\alpha}{2\pi i}M(\alpha)K^{21}_{34}\left[ \frac{1}{2}-\alpha,\frac{1}{2}+\alpha\right](w,\bar{w}). 
\end{align}
After recasting, it becomes a sum of a discrete spectrum of spinless blocks with integer scaling dimension $\Delta=1+n$ and a continuous spectrum of imaginary-spin blocks with scaling dimension $\Delta=1$, which is similar to the spectrum of~\cite{Atanasov:2021cje}. 
The meromorphic function $M(\alpha)$ is defined by 
\begin{align} \label{eq:Rho} M(\alpha)&=\frac{\Gamma(h_3'-h_4+\frac{1}{2}+\alpha)\Gamma(h_3'+h_4-\frac{1}{2}-\alpha)\Gamma(h_3'+h_4-\frac{1}{2}+\alpha)\Gamma(h_3'-h_4+\frac{1}{2}-\alpha)}{\Gamma(2h_3')^2}\nonumber\\
	 &=B\left(h_3'-h_4+\frac{1}{2}+\alpha,,h_3'+h_4-\frac{1}{2}-\alpha\right)B\left(h_3'-h_4+\frac{1}{2}-\alpha,,h_3'+h_4-\frac{1}{2}+\alpha\right). 
\end{align}
 Its residues give the coefficients of the individual blocks:
 \begin{align} 
	&\operatorname*{Res}\,M(\alpha)\Big|_{\alpha=h_3'-h_4+\frac{1}{2}+n}=-A^F(n),\quad \operatorname*{Res}\,M(\alpha)\Big|_{\alpha=h_3'+h_4-\frac{1}{2}+n}=- A^G(n),\quad n\ge0.
\end{align}
For the integral of $\alpha$ over the continuous spectrum, let's consider the region $0<\bar w<w<1$ (other regions can be obtained by analytically continuation). We can close the contour  clockwise to the right half of the complex $\alpha$-plane~\footnote{We refer the reader to the appendix of~\cite{Atanasov:2021cje} for the convergence argument, since the integral there has the same structure. In that reference, the contour is closed in the right half-plane for $0<w<\bar w<1$. Here our definition of $\alpha$ has the opposite sign,  which interchanges the roles of $w$ and $\bar w$ in the power factors. We therefore choose $0<\bar w<w<1$, where the same argument ensures that the right arc vanishes. }.  Besides  residues of $M(\alpha)$ at $\alpha=h_3'-h_4+\frac{1}{2}+n$ and $\alpha=h_3'+h_4-\frac{1}{2}+n$, there are also contributions from the hypergeometric functions ${}_2F_{1}$ inside $K^{21}_{34}$. The residue formula of the hypergeometric function is
\begin{align}
	\operatorname*{Res}\,{}_2F_1(h-a,h+b;2h;w)\Big|_{h=\frac{1-n}{2}}=\frac{(-1)^{n-1}(\frac{1-n}{2}-a)_n(\frac{1-n}{2}+b)_n}{2(n-1)!\,n!}{w^n}_2F_1(h-a,h+b;2h;w)\Big|_{h=\frac{1+n}{2}}.
\end{align}
 The residues of the ${}_2F_1$  turn out to cancel the discrete-spectrum contributions with $J=0$ and $\Delta=1+n$ in~\eqref{eq:2dSLT}. Consequently, the final contribution comes entirely from the residues of $M(\alpha)$, which are precisely the blocks $G_{34NM}^{21}$.
 
We have recast our blocks into a form whose spectrum is similar to that of~\cite{Atanasov:2021cje}. The light-ray transform framework of~\cite{Atanasov:2021cje} was developed for four-point amplitudes of massless scalars with a massive scalar exchange. In the infinite-mass limit $m\to\infty$, this exchange reduces to a contact interaction, so a conformal partial wave expansion of contact amplitudes is given in  ~\cite{Atanasov:2021cje} as the infinite mass limit. To make the correspondence with~\cite{Atanasov:2021cje} exact, we need to rewrite our expansion~\eqref{eq:2dSLT} as that infinite-mass limit. 

In the following, we restore the omitted factor $\delta(\beta)g\pi/2$, with $\beta=i\sum_{j=1}^{4}\lambda_j$, because it is important for the mass limit. First, we rewrite the discrete spectrum of spinless blocks as follows:
\begin{align}
 \frac{g\pi}{2}\delta(\beta) \mathcal{K}\equiv \delta(\beta)g\pi/2 \sum_{n=1}^{\infty}&\frac{n}{2\pi^2}M\left(\frac{n}{2}\right)B\left(\frac{1+n}{2}+h_{12},\frac{1+n}{2}-h_{12}\right)B\left(\frac{1+n}{2}+h_{34}',\frac{1+n}{2}-h_{34}'\right) \nonumber\\
	& \times\cos\pi\left(\frac{n}{2}+h_{12}\right)\cos\pi\left(\frac{n}{2}+h_{34}'\right)K^{21}_{34}\left[\frac{1+n}{2},\frac{1+n}{2}\right],
\end{align}
where we have introduced the shorthand notation $\mathcal{K}$.
This new form of the discrete spectrum can be written as the following infinite mass limit:
\begin{align}
 \frac{2}{\sin\pi\beta/2}\lim\limits_{m\to\infty}\sum_{n=1}^{\infty}\left(\frac{m}{2}\right)^{2\Delta_3-2}c_{12n}c_{3'4n}D^{nn}\cos\pi\left(\frac{n}{2}+h_{12}\right)\cos\pi\left(\frac{n}{2}+h_{34}'\right)M\left(\frac{n}{2}\right)K^{21}_{34}\left[\frac{1+n}{2},\frac{1+n}{2}\right],
\end{align}
with 
\begin{align}
	&c_{ijn}=\frac{\sqrt{g}}{m^3}\left(\frac{m}{2}\right)^{2h_i+2h_j}B\left(\frac{1+n}{2}+h_{ij},\frac{1+n}{2}-h_{ij}\right), \nonumber\\
	&D^{nn}=\frac{nm^2}{2\pi}.
\end{align}
In~\cite{Atanasov:2021cje}, the coefficients $c$ and $D$ are explained in terms of the light-ray OPE. Here our method of block decomposition is different, so we will not go further into these dynamical explanations; we keep only the formal form of these coefficients.
After substituting the coefficients $c$ and $D$ into the mass limit, we obtain explicitly
\begin{align}
& \frac{2}{\sin\pi\beta/2}\lim\limits_{m\to\infty}\frac{g\pi}{16}\left(\frac{m}{2}\right)^\beta\sum_{n=1}^{\infty}\frac{n}{2\pi^2}M\left(\frac{n}{2}\right)B\left(\frac{1+n}{2}+h_{12},\frac{1+n}{2}-h_{12}\right)B\left(\frac{1+n}{2}+h_{34}',\frac{1+n}{2}-h_{34}'\right) \nonumber\\
	& \times\cos\pi\left(\frac{n}{2}+h_{12}\right)\cos\pi\left(\frac{n}{2}+h_{34}'\right)K^{21}_{34}\left[\frac{1+n}{2},\frac{1+n}{2}\right] \nonumber \\
	&=\frac{2}{\sin\pi\beta/2}\lim\limits_{m\to\infty}\frac{g\pi}{16}\left(\frac{m}{2}\right)^\beta \mathcal{K}.
\end{align}
With the following identity which holds for purely imaginary $\beta$ or equivalently external states on the principal series~\cite{Atanasov:2021cje,Donnay:2020guq}
\begin{align}
	\lim\limits_{z\to 0}z^{-\beta}=\frac{1}{\Gamma(\beta)}\lim\limits_{z\to 0}\int_{0}^{\infty}d\omega\,\omega^{\beta-1}e^{-\omega z}=\frac{1}{\Gamma(\beta)}\int_{0}^{\infty}d\omega\,\omega^{\beta-1}=2\pi\beta\delta(\beta),
\end{align}
the infinite mass limit simplifies to  
\begin{align}
	\frac{2}{\sin\pi\beta/2}\lim\limits_{m\to\infty}\frac{g\pi}{16}\left(\frac{m}{2}\right)^\beta \mathcal{K}=	\frac{2}{\sin\pi\beta/2}\frac{g\pi}{16}\frac{2\pi\beta\delta(\beta)}{2^\beta} \mathcal{K}= \frac{g\pi}{2}\delta(\beta)\mathcal{K},
\end{align}
where the support   $\beta=0$  gives
\begin{align}
	\frac{\pi\beta/2}{\sin\pi\beta/2}=1. 
\end{align}
Therefore, we have proven the equivalence between the discrete spectrum and the infinite mass limit. 

Similarly, the integral over the continuous spectrum can be recast in the infinite mass limit as follows:
\begin{align}
	&\frac{g\pi}{2}\delta(\beta)\int_{i\mathbb{R}}\frac{d\alpha}{2\pi i}M(\alpha)K^{21}_{34}\left[ \frac{1}{2}-\alpha,\frac{1}{2}+\alpha\right](w,\bar{w}) \nonumber \\
	&=\frac{2}{\sin\pi\beta/2}\lim\limits_{m\to\infty}\frac{1}{2}\int_{i\mathbb{R}}d\alpha\,\left(\frac{m}{2}\right)^{2\Delta_3-2}c_{12\alpha}^L c_{3'4\alpha}^L D^{L,\alpha\alpha}M(\alpha) K^{21}_{34}\left[\frac{1}{2}-\alpha,\frac{1}{2}+\alpha\right],
\end{align}
with 
\begin{align}
	&c_{ij\alpha}^L=-\pi i\frac{\sqrt{g}}{m^3}\left(\frac{m}{2}\right)^{2h_i+2h_j}\frac{1}{\alpha}, \\
	&D^{L,\alpha\alpha}=-\frac{m^2\alpha^2}{\pi^2 i}.\nonumber
\end{align}
Again, we keep only the formal form of the coefficients. Substituting the coefficients $c^L$ and $D^L$, we obtain 
\begin{align}
	&\frac{g\pi}{2}\delta(\beta)\int_{i\mathbb{R}}\frac{d\alpha}{2\pi i}M(\alpha)K^{21}_{34}\left[ \frac{1}{2}-\alpha,\frac{1}{2}+\alpha\right](w,\bar{w}) \nonumber \\
	&=\frac{2}{\sin\pi\beta/2}\lim\limits_{m\to\infty}\frac{g\pi}{16}\left(\frac{m}{2}\right)^\beta\int_{i\mathbb{R}}\frac{d\alpha}{2\pi i}M(\alpha)K^{21}_{34}\left[ \frac{1}{2}-\alpha,\frac{1}{2}+\alpha\right](w,\bar{w})
\end{align}
Use (3.10) again, we have
\begin{align}
	\frac{2}{\sin\pi\beta/2}\lim\limits_{m\to\infty}\frac{g\pi}{16}\left(\frac{m}{2}\right)^\beta=\frac{g\pi}{2}\delta(\beta)
\end{align} 
Therefore, we have proven the infinite mass limit for the continuous spectrum. 

Putting things together,  our complex spin blocks admits the following infinite mass limit 
\begin{align}
 &\frac{2}{\sin\pi\beta/2}\lim\limits_{m\to\infty}\Bigg( \frac{1}{2}\int_{i\mathbb{R}}d\alpha\,\left(\frac{m}{2}\right)^{2\Delta_3-2}c_{12\alpha}^L c_{3'4\alpha}^L D^{L,\alpha\alpha}M(\alpha) K^{21}_{34}\left[\frac{1}{2}-\alpha,\frac{1}{2}+\alpha\right] \nonumber\\
	& +\sum_{n=1}^{\infty}\left(\frac{m}{2}\right)^{2\Delta_3-2}c_{12n}c_{3'4n}D^{nn}\cos\pi\left(\frac{n}{2}+h_{12}\right)\cos\pi\left(\frac{n}{2}+h_{34}'\right)M\left(\frac{n}{2}\right)K^{21}_{34}\left[\frac{1+n}{2},\frac{1+n}{2}\right]  \Bigg) 
\end{align}
which is exactly the expression in Eq.~(6.1) of the light-ray transform framework of~\cite{Atanasov:2021cje}.

\section{Conclusion}

In this work we perform the conformal block decomposition of celestial amplitudes of massless scalars, focusing on the nontrivial-monodromy sector left over from Part I. We obtain new expansion formulas for the Appell-type function $F_1$ and $G_2$ with mixed arguments. The resulting blocks carry complex spins $J=-1-2n+i\lambda$ with $\lambda\in\mathbb R$ and scaling dimension $\Delta=1$, and they satisfy crossing symmetry as expected. The blocks of the trivial-monodromy sector obtained in Part I are spinless.  It is intriguing that the spinless blocks have trivial monodromy while the spinning blocks have nontrivial monodromy. This might answer the question raised in~\cite{Bhattacharyya:2025nfp}, where the Burchnall-Chaundy expansion is used for celestial blocks in effective theories of gravity and only spinless blocks are obtained.  This may indicate a deeper connection, which we leave for future work.

The scaling dimension $\Delta=1$ is reminiscent of~\cite{Atanasov:2021cje}. We therefore recast these blocks in the form of the infinite-mass limit in Eq.~(6.1)  of~\cite{Atanasov:2021cje}. Within the light-ray transform framework of~\cite{Atanasov:2021cje}, our block expansion becomes a sum of a discrete spectrum of spinless blocks with integer scaling dimension $\Delta=1+n$ and a continuous spectrum of imaginary-spin blocks with scaling dimension $\Delta=1$. In~\cite{Atanasov:2021cje}, the conformal partial wave expansion admits a light-ray interpretation. Our aim here is not to establish a deeper dynamical connection, but to show that our complex-spin blocks can be recast into the same form as in~\cite{Atanasov:2021cje}. Since we perform the block decomposition for different amplitudes and with different methods, we cannot claim any deeper connection at this stage. This is also why we have not recast the other 2d `channels'.  A better understanding of this connection to the light-ray transform framework of~\cite{Atanasov:2021cje} would be an important step toward a rigorous foundation for CCFT, and we leave it for future work.

\appendix
\section{Identities of the Appell Hypergeometric function}
\label{sec:appendixA}
The Appell hypergeometric series is defined as
\begin{align}
	\label{eq:F1Series}
	F_1\left(a , b_1, b_2 , c , x, y\right)=\sum_{m, n=0}^{\infty} \frac{(a)_{m+n}(b_1)_m\left(b_2\right)_n}{(c)_{m+n} m ! n !} x^m y^n,\quad \max (|x|,|y|)<1,   
\end{align}
where $(a)_k$ is the Pochhammer symbol 
\begin{align}
	(a)_k\coloneqq \frac{\Gamma(a+k)}{\Gamma(a)}.    
\end{align}
Its analytic continuation is the Appell hypergeometric function $F_1$ of two complex variables $x$ and $y$. Here we use the following integral representation~\cite{NIST:DLMF} 
\begin{align}
	\label{eq:F1Integral}
	F_1\left(a , b_1, b_2 , c  , x, y\right)=\frac{1}{B(a,c-a)} \int_0^1 \frac{u^{a-1}(1-u)^{c-a-1}}{(1-u x)^{b_1}(1-u y)^{b_2}} \mathrm{d} u,\quad \Re c>0,  \Re(c-a)>0. 
\end{align}
with the Euler beta function $B(x,y)=\Gamma(x)\Gamma(y)/\Gamma(x+y)$. For  numerical evaluation of Appell,  see~\cite{Bera:2024hlq}. 

The Appell hypergeometric function can be factorized into a sum of products of two Gauss hypergeometric functions by the Burchnall-Chaundy expansion~\cite{BURCHNALL1,BURCHNALL2} 
\begin{align}
	\label{eq:F1BCExp}
	F_1\left(a , b_1, b_2 , c  , x, y\right) =\sum_{n=0}^\infty & {(a)_n(b_1)_n(b_2)_n(c-a)_n \over n!(c+n-1)_n (c)_{2n}}\,x^n y^n\nonumber\\ 
	&\times {}_{2}F_1\left({a+n,b_1+n\atop c+2n};x\right) {}_{2}F_1\left({a+n,b_2+n\atop c+2n};y\right)\ .
\end{align}
The Appell hypergeometric function has the following  transformation identities~\cite{Vavasseur1} 
\begin{align}
	\label{eq:ItUchannel}
	&(-x)^{-\beta}(-y)^{-\beta^{\prime}} F_1\left(1+\beta+\beta^{\prime}-\gamma, \beta, \beta^{\prime}, 1+\beta+\beta^{\prime}-\alpha , \frac{1}{x}, \frac{1}{y}\right) \nonumber\\
	& = (1-x)^{-\beta}(1-y)^{-\beta^{\prime}} F_1\left(\gamma-\alpha, \beta, \beta^{\prime}, 1+\beta+\beta^{\prime}-\alpha , \frac{1}{1-x}, \frac{1}{1-y}\right),
\end{align}
and  
\begin{align}
	\label{eq:IuTchannel}
& F_1\left(\alpha, \beta, \beta^{\prime}, 1+\alpha+\beta+\beta^{\prime}-\gamma , 1-x, 1-y\right) \nonumber\\
& = x^{-\beta} y^{-\beta^{\prime}} F_1\left(1+\beta+\beta^{\prime}-\gamma, \beta, \beta^{\prime}, 1+\alpha+\beta+\beta^{\prime}-\gamma , \frac{x-1}{x}, \frac{y-1}{y}\right).
\end{align}
The Appell hypergeometric function $F_1$ has the following analytic continuations~\cite{Olsson1964,Bezrodnykh2017}
\begin{align}
	\label{eq:F1toOne}
	\begin{aligned}
		& F_1\left(a, b_1, b_2, c, x, y\right)=\frac{\Gamma(c) \Gamma\left(c-a-b_1-b_2\right)}{\Gamma(c-a) \Gamma\left(c-b_1-b_2\right)} F_1\left(a, b_1, b_2, 1+a+b_1+b_2-c, 1-x, 1-y\right) \\
		& \quad+\frac{\Gamma(c) \Gamma\left(a+b_2-c\right)}{\Gamma(a) \Gamma\left(b_2\right)}(1-x)^{-b_1}(1-y)^{c-a-b_2} F_1\left(c-a, b_1, c-b_1-b_2, c-a-b_2+1, \frac{1-y}{1-x}, 1-y\right) \\
		& \quad+\frac{\Gamma(c) \Gamma\left(c-a-b_2\right) \Gamma\left(a+b_1+b_2-c\right)}{\Gamma(a) \Gamma\left(b_1\right) \Gamma(c-a)}(1-x)^{c-a-b_1-b_2} \\
		& \quad \times G_2\left(c-b_1-b_2, b_2, a+b_1+b_2-c, c-a-b_2, x-1, \frac{1-y}{x-1}\right),
	\end{aligned}
\end{align}
and 
\begin{align}
	\label{eq:F1toInf}
	\begin{aligned}
		& F_1\left(a, b_1, b_2, c, x, y\right)=\frac{\Gamma(c) \Gamma\left(a-b_1-b_2\right)}{\Gamma(a) \Gamma\left(c-b_1-b_2\right)}(-x)^{-b_1}(-y)^{-b_2} F_1\left(1+b_1+b_2-c, b_1, b_2, 1+b_1+b_2-a, \frac{1}{x}, \frac{1}{y}\right)\\
		& \quad+ \frac{\Gamma(c) \Gamma\left(b_2-a\right)}{\Gamma\left(b_2\right) \Gamma(c-a)}(-y)^{-a} F_1\left(a, b_1, 1+a-c, 1+a-b_2, \frac{x}{y}, \frac{1}{y}\right) \\
		& \quad+\frac{\Gamma(c) \Gamma\left(a-b_2\right) \Gamma\left(b_1+b_2-a\right)}{\Gamma(a) \Gamma\left(b_1\right) \Gamma(c-a)}(-x)^{b_2-a}(-y)^{-b_2} G_2\left(1+a-c, b_2, b_1+b_2-a, a-b_2,-\frac{1}{x}, -\frac{x}{y}\right).
	\end{aligned}
\end{align}
The   Horn function $G_2$   is defined as an analytic continuation of the following series
\begin{align}
	\label{eq:G2}
	\begin{aligned}
		& G_2\left(a_1, a_2, b_1, b_2, x, y\right)=\sum_{\substack{m,n=0}}^{\infty}\left(a_1\right)_m\left(a_2\right)_n  \left(b_1\right)_{n-m}\left(b_2\right)_{m-n} \frac{x^m y^n}{m ! n !}, \quad|x|<1, |y|<1.
	\end{aligned}    
\end{align}
For convergence estimates of Horn series, see~\cite{Bezrodnykh:2024acj}.
The various $G_2$ functions and various $F_1$ functions form a complete system of solutions for the Appell hypergeometric differential equations~\cite{erdelyi1950}. This is the reason for the appearance of the $G_2$ function in the analytic continuation of $F_1$. Any solution of the Appell hypergeometric differential equations can be written as a linear combination of three linearly independent Appell hypergeomtric functions~\cite{erdelyi1950}.




\bibliographystyle{JHEP}
\bibliography{celestial_amplitude}

\providecommand{\href}[2]{#2}\begingroup\raggedright\begin{thebibliography}{10}

\bibitem{Fan:2023lky}
W.~Fan, \emph{{Celestial conformal blocks of massless scalars and analytic
  continuation of the Appell function F$_{1}$}},
  \href{https://doi.org/10.1007/JHEP01(2024)145}{\emph{JHEP} {\bfseries 01}
  (2024) 145} [\href{https://arxiv.org/abs/2311.11345}{{\ttfamily
  2311.11345}}].

\bibitem{Zhu:2026ofh}
B.~Zhu, \emph{{Topics in Celestial holography: A bottom-up perspective}},
  \href{https://doi.org/10.1016/j.physrep.2026.08.001}{\emph{Phys. Rept.}
  {\bfseries 1200} (2026) 1}
  [\href{https://arxiv.org/abs/2606.24285}{{\ttfamily 2606.24285}}].

\bibitem{Ball:2024oqa}
A.~Ball, \emph{{Currents in celestial CFT}},
  \href{https://doi.org/10.1142/S0217732324300076}{\emph{Mod. Phys. Lett. A}
  {\bfseries 39} (2024) 2430007}
  [\href{https://arxiv.org/abs/2407.13558}{{\ttfamily 2407.13558}}].

\bibitem{Donnay:2023mrd}
L.~Donnay, \emph{{Celestial holography: An asymptotic symmetry perspective}},
  \href{https://doi.org/10.1016/j.physrep.2024.04.003}{\emph{Phys. Rept.}
  {\bfseries 1073} (2024) 1}
  [\href{https://arxiv.org/abs/2310.12922}{{\ttfamily 2310.12922}}].

\bibitem{McLoughlin:2022ljp}
T.~McLoughlin, A.~Puhm and A.-M.~Raclariu, \emph{{The SAGEX review on
  scattering amplitudes chapter 11: soft theorems and celestial amplitudes}},
  \href{https://doi.org/10.1088/1751-8121/ac9a40}{\emph{J. Phys. A} {\bfseries
  55} (2022) 443012} [\href{https://arxiv.org/abs/2203.13022}{{\ttfamily
  2203.13022}}].

\bibitem{Pasterski:2021rjz}
S.~Pasterski, \emph{{Lectures on celestial amplitudes}},
  \href{https://doi.org/10.1140/epjc/s10052-021-09846-7}{\emph{Eur. Phys. J. C}
  {\bfseries 81} (2021) 1062}
  [\href{https://arxiv.org/abs/2108.04801}{{\ttfamily 2108.04801}}].

\bibitem{Raclariu:2021zjz}
A.-M.~Raclariu, \emph{{Lectures on Celestial Holography}},
  \href{https://arxiv.org/abs/2107.02075}{{\ttfamily 2107.02075}}.

\bibitem{Fan:2021isc}
W.~Fan, A.~Fotopoulos, S.~Stieberger, T.R.~Taylor and B.~Zhu, \emph{{Conformal
  blocks from celestial gluon amplitudes}},
  \href{https://doi.org/10.1007/JHEP05(2021)170}{\emph{JHEP} {\bfseries 05}
  (2021) 170} [\href{https://arxiv.org/abs/2103.04420}{{\ttfamily
  2103.04420}}].

\bibitem{Sabrina:2017shadow}
S.~Pasterski, ``{Soft Shadows}.'' \url{https://physicsgirl.com/ss.pdf}, mar,
  2017.

\bibitem{Crawley:2021ivb}
E.~Crawley, N.~Miller, S.A.~Narayanan and A.~Strominger, \emph{{State-operator
  correspondence in celestial conformal field theory}},
  \href{https://doi.org/10.1007/JHEP09(2021)132}{\emph{JHEP} {\bfseries 09}
  (2021) 132} [\href{https://arxiv.org/abs/2105.00331}{{\ttfamily
  2105.00331}}].

\bibitem{Sharma:2021gcz}
A.~Sharma, \emph{{Ambidextrous light transforms for celestial amplitudes}},
  \href{https://doi.org/10.1007/JHEP01(2022)031}{\emph{JHEP} {\bfseries 01}
  (2022) 031} [\href{https://arxiv.org/abs/2107.06250}{{\ttfamily
  2107.06250}}].

\bibitem{Furugori:2023hgv}
H.~Furugori, N.~Ogawa, S.~Sugishita and T.~Waki, \emph{{Celestial two-point
  functions and rectified dictionary}},
  \href{https://doi.org/10.1007/JHEP02(2024)063}{\emph{JHEP} {\bfseries 02}
  (2024) 063} [\href{https://arxiv.org/abs/2312.07057}{{\ttfamily
  2312.07057}}].

\bibitem{Liu:2026yoh}
R.~Liu, Z.~Liu and W.-J.~Ma, \emph{{Shadow Completion in Celestial OPEs}},
  \href{https://arxiv.org/abs/2606.20433}{{\ttfamily 2606.20433}}.

\bibitem{Himwich:2025bza}
E.~Himwich and M.~Pate, \emph{{Shadow celestial operator product expansions}},
  \href{https://doi.org/10.1007/JHEP11(2025)139}{\emph{JHEP} {\bfseries 11}
  (2025) 139} [\href{https://arxiv.org/abs/2505.09499}{{\ttfamily
  2505.09499}}].

\bibitem{Liu:2025voe}
R.~Liu and W.-J.~Ma, \emph{{Regular celestial amplitudes}},
  \href{https://doi.org/10.1007/JHEP09(2026)049}{\emph{JHEP} {\bfseries 09}
  (2026) 049} [\href{https://arxiv.org/abs/2512.05882}{{\ttfamily
  2512.05882}}].

\bibitem{Liu:2024vmx}
R.~Liu and W.-J.~Ma, \emph{{Celestial optical theorem}},
  \href{https://doi.org/10.1103/PhysRevD.111.025017}{\emph{Phys. Rev. D}
  {\bfseries 111} (2025) 025017}
  [\href{https://arxiv.org/abs/2404.18898}{{\ttfamily 2404.18898}}].

\bibitem{Dolan:2011dv}
F.~Dolan and H.~Osborn, \emph{{Conformal Partial Waves: Further Mathematical
  Results}},  \href{https://arxiv.org/abs/1108.6194}{{\ttfamily 1108.6194}}.

\bibitem{Osborn:2012vt}
H.~Osborn, \emph{{Conformal Blocks for Arbitrary Spins in Two Dimensions}},
  \href{https://doi.org/10.1016/j.physletb.2012.09.045}{\emph{Phys. Lett.}
  {\bfseries B718} (2012) 169}
  [\href{https://arxiv.org/abs/1205.1941}{{\ttfamily 1205.1941}}].

\bibitem{SimmonsDuffin:2012uy}
D.~Simmons-Duffin, \emph{{Projectors, Shadows, and Conformal Blocks}},
  \href{https://doi.org/10.1007/JHEP04(2014)146}{\emph{JHEP} {\bfseries 04}
  (2014) 146} [\href{https://arxiv.org/abs/1204.3894}{{\ttfamily 1204.3894}}].

\bibitem{BURCHNALL1}
J.L.~BURCHNALL and T.W.~CHAUNDY, \emph{{EXPANSIONS OF APPELL'S DOUBLE
  HYPERGEOMETRIC FUNCTIONS}},
  \href{https://doi.org/10.1093/qmath/os-11.1.249}{\emph{The Quarterly Journal
  of Mathematics} {\bfseries os-11} (1940) 249}.

\bibitem{BURCHNALL2}
J.L.~BURCHNALL and T.W.~CHAUNDY, \emph{{EXPANSIONS OF APPELL'S DOUBLE
  HYPER-GEOMETRIC FUNCTIONS (II)}},
  \href{https://doi.org/10.1093/qmath/os-12.1.112}{\emph{The Quarterly Journal
  of Mathematics} {\bfseries os-12} (1941) 112}.

\bibitem{Caron-Huot:2017vep}
S.~Caron-Huot, \emph{{Analyticity in Spin in Conformal Theories}},
  \href{https://doi.org/10.1007/JHEP09(2017)078}{\emph{JHEP} {\bfseries 09}
  (2017) 078} [\href{https://arxiv.org/abs/1703.00278}{{\ttfamily
  1703.00278}}].

\bibitem{Kravchuk:2018htv}
P.~Kravchuk and D.~Simmons-Duffin, \emph{{Light-ray operators in conformal
  field theory}}, \href{https://doi.org/10.1007/JHEP11(2018)102}{\emph{JHEP}
  {\bfseries 11} (2018) 102}
  [\href{https://arxiv.org/abs/1805.00098}{{\ttfamily 1805.00098}}].

\bibitem{Kologlu:2019mfz}
M.~Kologlu, P.~Kravchuk, D.~Simmons-Duffin and A.~Zhiboedov, \emph{{The
  light-ray OPE and conformal colliders}},
  \href{https://doi.org/10.1007/JHEP01(2021)128}{\emph{JHEP} {\bfseries 01}
  (2021) 128} [\href{https://arxiv.org/abs/1905.01311}{{\ttfamily
  1905.01311}}].

\bibitem{Atanasov:2021cje}
A.~Atanasov, W.~Melton, A.-M.~Raclariu and A.~Strominger, \emph{{Conformal
  block expansion in celestial CFT}},
  \href{https://doi.org/10.1103/PhysRevD.104.126033}{\emph{Phys. Rev. D}
  {\bfseries 104} (2021) 126033}
  [\href{https://arxiv.org/abs/2104.13432}{{\ttfamily 2104.13432}}].

\bibitem{Guevara:2021tvr}
A.~Guevara, \emph{{Celestial OPE blocks}},
  \href{https://arxiv.org/abs/2108.12706}{{\ttfamily 2108.12706}}.

\bibitem{Banerjee:2022hgc}
S.~Banerjee, R.~Basu and S.~Atul~Bhatkar, \emph{{Light transformed gluon
  correlators in CCFT}},
  \href{https://doi.org/10.1007/JHEP01(2023)075}{\emph{JHEP} {\bfseries 01}
  (2023) 075} [\href{https://arxiv.org/abs/2203.06657}{{\ttfamily
  2203.06657}}].

\bibitem{Hu:2022syq}
Y.~Hu, L.~Lippstreu, M.~Spradlin, A.Y.~Srikant and A.~Volovich,
  \emph{{Four-point correlators of light-ray operators in CCFT}},
  \href{https://doi.org/10.1007/JHEP07(2022)104}{\emph{JHEP} {\bfseries 07}
  (2022) 104} [\href{https://arxiv.org/abs/2203.04255}{{\ttfamily
  2203.04255}}].

\bibitem{De:2022gjn}
S.~De, Y.~Hu, A.~Yelleshpur~Srikant and A.~Volovich, \emph{{Correlators of four
  light-ray operators in CCFT}},
  \href{https://doi.org/10.1007/JHEP10(2022)170}{\emph{JHEP} {\bfseries 10}
  (2022) 170} [\href{https://arxiv.org/abs/2206.08875}{{\ttfamily
  2206.08875}}].

\bibitem{Jorge-Diaz:2022dmy}
C.~Jorge-Diaz, S.~Pasterski and A.~Sharma, \emph{{Celestial amplitudes in an
  ambidextrous basis}},
  \href{https://doi.org/10.1007/JHEP02(2023)155}{\emph{JHEP} {\bfseries 02}
  (2023) 155} [\href{https://arxiv.org/abs/2212.00962}{{\ttfamily
  2212.00962}}].

\bibitem{Surubaru:2025qhs}
I.~Surubaru and B.~Zhu, \emph{{Conformal blocks from celestial graviton
  amplitudes}}, \href{https://doi.org/10.1007/JHEP06(2025)174}{\emph{JHEP}
  {\bfseries 06} (2025) 174}
  [\href{https://arxiv.org/abs/2501.05805}{{\ttfamily 2501.05805}}].

\bibitem{Casali:2026epz}
E.~Casali and R.G.~Pozzi, \emph{{Celestial Regge theory}},
  \href{https://doi.org/10.1007/JHEP06(2026)228}{\emph{JHEP} {\bfseries 06}
  (2026) 228} [\href{https://arxiv.org/abs/2602.03573}{{\ttfamily
  2602.03573}}].

\bibitem{NIST:DLMF}
``{\it NIST Digital Library of Mathematical Functions}.''
  \url{https://dlmf.nist.gov/}, Release 1.1.11 of 2023-09-15.

\bibitem{DiFrancesco:1997nk}
P.~Di~Francesco, P.~Mathieu and D.~Senechal, \emph{{Conformal Field Theory}},
  Graduate Texts in Contemporary Physics, Springer-Verlag, New York (1997),
  \href{https://doi.org/10.1007/978-1-4612-2256-9}{10.1007/978-1-4612-2256-9}.

\bibitem{Donnay:2020guq}
L.~Donnay, S.~Pasterski and A.~Puhm, \emph{{Asymptotic Symmetries and Celestial
  CFT}}, \href{https://doi.org/10.1007/JHEP09(2020)176}{\emph{JHEP} {\bfseries
  09} (2020) 176} [\href{https://arxiv.org/abs/2005.08990}{{\ttfamily
  2005.08990}}].

\bibitem{Bhattacharyya:2025nfp}
A.~Bhattacharyya, S.~Ghosh and S.~Pal, \emph{{The sky remembers everything:
  Celestial amplitude, shadow and OPE in quadratic EFT of gravity}},
  \href{https://doi.org/10.21468/SciPostPhys.19.2.041}{\emph{SciPost Phys.}
  {\bfseries 19} (2025) 041}
  [\href{https://arxiv.org/abs/2505.02899}{{\ttfamily 2505.02899}}].

\bibitem{Bera:2024hlq}
S.~Bera and T.~Pathak, \emph{{Analytic continuations and numerical evaluation
  of the Appell F1, F3, Lauricella FD(3) and Lauricella-Saran FS(3) and their
  application to Feynman integrals}},
  \href{https://doi.org/10.1016/j.cpc.2024.109386}{\emph{Comput. Phys. Commun.}
  {\bfseries 306} (2025) 109386}
  [\href{https://arxiv.org/abs/2403.02237}{{\ttfamily 2403.02237}}].

\bibitem{Vavasseur1}
R.~Le~Vavasseur, \emph{Sur le syst\`eme d{\textquoteright}\'equations aux
  d\'eriv\'ees partielles simultan\'ees auxquelles satisfait la s\'erie
  hyperg\'eom\'etrique \`a deux variables ${\rm f}_1\left(\alpha , \beta ,
  \beta ^{\prime },\gamma ; x, y\right)$}, {\emph{Annales de la Facult\'e des
  sciences de Toulouse pour les sciences math\'ematiques et les sciences
  physiques} {\bfseries 1e s{\'e}rie, 7} (1893) F1}.

\bibitem{Olsson1964}
P.O.M.~{Olsson}, \emph{{Integration of the Partial Differential Equations for
  the Hypergeometric Functions F$_{1}$ and F$_{D}$ of Two and More Variables}},
  \href{https://doi.org/10.1063/1.1704134}{\emph{Journal of Mathematical
  Physics} {\bfseries 5} (1964) 420}.

\bibitem{Bezrodnykh2017}
S.I.~{Bezrodnykh}, \emph{{Analytic continuation of the Appell function F $_{1}$
  and integration of the associated system of equations in the logarithmic
  case}}, \href{https://doi.org/10.1134/S0965542517040042}{\emph{Computational
  Mathematics and Mathematical Physics} {\bfseries 57} (2017) 559}.

\bibitem{Bezrodnykh:2024acj}
S.I.~Bezrodnykh and O.V.~Dunin-Barkovskaya, \emph{{Estimation of the remainder
  terms of certain Horn hypergeometric series}},
  \href{https://doi.org/10.31857/S0044466924120016}{\emph{Zh. Vych. Mat. Mat.
  Fiz.} {\bfseries 64} (2024) 2737}.

\bibitem{erdelyi1950}
A.~Erd{\'e}lyi, \emph{{Hypergeometric functions of two variables}},
  \href{https://doi.org/10.1007/BF02392635}{\emph{Acta Mathematica} {\bfseries
  83} (1950) 131 }.

\end{thebibliography}\endgroup

\end{document}